\documentclass[12pt, a4paper]{article}

\usepackage{amsmath}
\usepackage{amsfonts}
\usepackage{amssymb}
\usepackage{cite}
\usepackage{multicol,multirow}
\usepackage{graphicx, physics, subcaption}
\usepackage{graphics, epsfig}
\usepackage{epsf}
\usepackage{epstopdf}
\usepackage[usenames,dvipsnames]{color}

\usepackage{colortbl}
\definecolor{summersky}{cmyk}{0.71,0.33,0,0.14}
\definecolor{flamingo}{cmyk}{0,0.51,0.71,0.14}
\definecolor{rp}{cmyk}{0.2, 1, 0.6, 0}
\definecolor{pacificblue}{cmyk}{0.95,0.3,0, 0.19}
\definecolor{gray60}{cmyk}{0.4,0.4,0,0.8}

\newif\ifshowquarticreview
\showquarticreviewtrue
\definecolor{quarticreviewblue}{rgb}{0.05,0.23,0.54}

\numberwithin{equation}{section}

\usepackage[colorlinks,bookmarks=false, hypertexnames=true]{hyperref}
\hypersetup{
	breaklinks=true,
	pdfstartview={FitH},    % fits the width of the page to the window
	colorlinks=true,       % false: boxed links; true: colored links
	linkcolor=blue,          % color of internal links
	citecolor=red,        % color of links to bibliography
	filecolor=magenta,      % color of file links
	urlcolor=red,           % color of external links
	anchorcolor=green,      % Color for anchor text
	linktocpage=true
}

\newcommand{\nc}{\newcommand}

\nc{\ba}{\begin{eqnarray}}
\nc{\ea}{\end{eqnarray}}

\nc{\calR}{{\cal{R}}}
\nc{\calP}{{\cal{P}}}
\nc{\cN}{ {\cal{N}} }

\def\bfk{{\bf k}}

\def\bfp{{\bf p}}
\def\bfx{{\bf x}}

\begin{document}

\def\thefootnote{\fnsymbol{footnote}}
%%%%%%%%%%%%%%%%%%%%%%%%%%%%%%%%%%%%%%%%%%%%%%%%%%%%%

\begin{center}
{\bf {\large
Massive Spectator Loops in the Primordial Tensor Spectrum} }
\\[0.5cm]

{ Hassan Firouzjahi $\footnote{firouz@ipm.ir}$, 
Haidar Sheikhahmadi $\footnote{h.sh.ahmadi@gmail.com}$ }   \\[0.5cm]
\small \textit{School of Astronomy, Institute for Research in Fundamental Sciences (IPM) \\ P.~O.~Box 19395-5746, Tehran, Iran}

\end{center}

\vspace{.3cm}
\hrule
%\vspace{0.0cm}
%%%%%%%%%%%%%%%%%%%%%%%%%%%%%%%%%%%%%%%%%%%%%%%%
\begin{abstract}

We study the one-loop corrections to the primordial gravitational-wave power spectrum induced by a massive spectator field during inflation. Approximating the inflationary background by an exact de Sitter spacetime, we employ dimensional regularization and the perturbative in-in formalism to calculate the loop corrections for arbitrary values of the spectator field mass \(m\).  Using a Green function method, we develop an analytical approach to evaluate the nested in-in integrals associated with the cubic interaction Hamiltonian. The secular growth present in the individual cubic and quartic contributions cancels in their bare sum at fixed regulated dimension. We compute the contribution of local curvature counterterms to the tensor spectrum and use it to absorb the remaining time-independent ultraviolet pole at fixed renormalized Hubble rate. The resulting renormalized spectrum freezes on superhorizon scales, with a finite mass-dependent shift in its amplitude in the chosen subtraction prescription. In the heavy-mass limit, \(m\gg H\), the direct contributions of order \(m^4/M_P^4\) cancel at fixed Hubble rate \(H\), leaving a correction of order \(m^2H^2/M_P^4\), up to a logarithmic dependence. We independently reproduce this result from the one-loop effective action, identifying the leading heavy-mass contribution with the renormalization of Newton's constant. 

\end{abstract}

\vspace{0.3cm}
\hrule

\newpage

%%%%%%%%%%%%%%%%%%%%%%%%%%%%%%%%%%%%%%
\section{Introduction}
\label{sec:intro}

The simplest models of inflation are based on the dynamics of a single field with a nearly flat potential, but it is expected that many light and heavy spectator fields exist in the early universe as well. This is quite natural, given that many scenarios  beyond the Standard Model of particle physics exhibit diverse populations of fundamental fields of various spins and masses.  The basic predictions of inflation concern nearly scale-invariant and Gaussian scalar perturbations which are consistent with various cosmological observations \cite{Planck:2018jri}.  However, tensor perturbations are a fundamental ingredient of any theory of gravity
and of models of the early universe, with their amplitude being directly related to the energy scale of the primordial universe. In the inflationary setup approximated by a nearly de Sitter (dS) background with the Hubble rate $H$, the tensor power spectrum scales like $H^2/M_P^2$ where $M_P$ is the reduced Planck mass. The measurements of CMB $B$-mode polarization bound the primordial tensor-to-scalar ratio and thereby constrain $H/M_P$ \cite{orig46}.

The tree-level predictions for the scalar and tensor power spectra are obtained within the framework of cosmological perturbation theory \cite{Kodama:1984ziu, Mukhanov:1990me, Weinberg:2008zzc}. To investigate how quantum fluctuations of additional fields affect these predictions, one has to employ the formalism of quantum field theory (QFT) in curved spacetime \cite{Birrell:1982ix, Fulling:1989nb, Parker:2009uva}. This raises questions concerning the choice of vacuum state and the regularization and renormalization of UV divergences. As in QFT in flat spacetime, one can use the dimensional regularization (DR) scheme in curved spacetime, together with local counterterms, to deal with these divergences \cite{tHooft:1972tcz, tHooft:1974toh,
Bollini:1972ui,  Deser:1974cz, Dowker:1975tf, Barvinsky:1985an, Onemli:2002hr, Brunier:2004sb, Miao:2005am, Prokopec:2008gw, Miao:2010vs, Glavan:2021adm, Glavan:2020gal}. An advantage of DR is that it can be implemented in a generally covariant manner by studying the quantum fields in a curved $D$-dimensional spacetime. A further difficulty in calculating loop corrections during inflation is that the mode functions in the dS background are time-dependent, making the corresponding in-in time and momentum integrals challenging to evaluate analytically. These issues arise in particular when calculating the contribution of scalar fluctuations to the tensor power spectrum.

The question of loop corrections in the spectrum of tensor perturbations  induced by the light inflaton field  was 
studied  in  \cite{Ballesteros:2024qqx} and \cite{Braglia:2025cee}.
For related works on quantum loop corrections in the tensor spectrum see  \cite{Park:2011ww, Park:2011kg, Leonard:2014zua, Miao:2024atw, Miao:2024nsz, Dimastrogiovanni:2022afr, Comelli:2022ikb, Kong:2024lac, Firouzjahi:2023btw, FengFermionTensor}.   At leading order in slow roll, Ballesteros et al.~\cite{Ballesteros:2024qqx} calculated the scalar-loop correction to the tensor power spectrum for effectively massless scalar fluctuations using dimensional regularization and local counterterms. Braglia and Pinol~\cite{Braglia:2025cee} extended the calculation to nontrivial scalar sound speed within the effective field theory of inflationary fluctuations. Both works demonstrated the absence of secular growth in the late-time tensor spectrum. Further developments of the in-in subtraction and renormalization methods are given in Refs.~\cite{BGRbis,BallesterosBackgroundIndependent}. Tensor loop corrections from spectator fields have also been studied for fields in their adiabatic vacua, an excited scalar spectator, and a non-canonical spectator with time-dependent couplings~\cite{delRioTensorBounds,OtaExcitedTensor,LiNoncanonicalTensor}.

The in-in formalism \cite{Schwinger,Keldysh} and its applications to curved spacetime and cosmological correlation functions are further developed in Refs.~\cite{Calzetta,Maldacena,Weinberg:2005vy,Weinberg2006, ChenWang}.  In dS spacetime,  Ref. \cite{FrobConformalTensor} studied the tensor correlator induced by conformally coupled massless scalars (see also Ref.~\cite{FrobRiemannCorrelator} for the Riemann correlator), while Ref. \cite{Perez} calculated stress-tensor correlators for arbitrary scalar mass. The latter is an ingredient of the tensor response but does not by itself determine the equal-time tensor spectrum. Related recent studies concern the quantum and classical contributions to the tensor spectrum and the matter-induced graviton self-energy~\cite{Hauser,Foraci}. The soft-tensor cancellation of Ref.~\cite{EmaSoftTensor} is related to residual spatial diffeomorphisms~\cite{Goldberger}; the freezing of the scalar spectrum has also been studied in Ref.~\cite{orig45}.

Our motivation is to investigate the effects of a massive spectator field on the tensor power spectrum. The vacuum energy of a heavy field scales as $m^4$ (up to a logarithm)~\cite{orig42,orig43,orig44,Firouzjahi:2023wbe,Firouzjahi:2024tyt}. Does a correction of this order also survive in the tensor spectrum? To address this question, we distinguish the effects of the vacuum energy on the background Hubble rate from the direct correction to the tensor spectrum at fixed renormalized $H$. We calculate the latter in an exact dS background for a real, minimally coupled scalar field of arbitrary constant mass $m$.

The quartic interaction involves a single in-in time integral, whereas the cubic interaction involves two nested time integrals. To handle the latter, we employ the tensor Green function and reduce the nested integral to scalar moments which can be expressed in terms of the moment already calculated for the quartic interaction and its mass derivative. We keep the mass ratio $\beta=m/H$ exact and retain the dimensional dependence required for the finite part. An important result is that the secular terms from the two interactions cancel at regulated dimension, before counterterm subtraction. This extends the superhorizon conservation found in Refs.~\cite{Ballesteros:2024qqx,Braglia:2025cee} to arbitrary spectator mass. The remaining local UV pole is absorbed by the tensor counterterms, leaving a finite shift of the frozen amplitude. In the massless limit, the coefficient of the scale logarithm agrees with Ref.~\cite{Ballesteros:2024qqx} after accounting for the polarization convention.

Interestingly, for $m\gg H$ we find that the direct terms of order $m^4$ cancel, and the leading renormalized correction scales as $m^2H^2/M_P^4$ up to a logarithm. In the stated subtraction prescription it agrees, including its finite constant, with the contribution of the local $m^2R$ term in the heavy-mass effective action~\cite{VassilevichCT,Markkanen:2018bfx,Franchino}. This threshold correction is incorporated into Newton's constant when matched below the spectator mass~\cite{Appelquist,Donoghue}. The vacuum energy of order $m^4$ can nevertheless affect the tensor spectrum indirectly through its effect on $H$.

The paper is organized as follows. In Section~\ref{prelim} we present the interaction Hamiltonians and mode functions. In Sections~3 and~4 we calculate the quartic and cubic loop corrections, respectively, relegating technical details to Appendices~A and~B. In Section~5 we calculate the counterterm contributions, and in Section~\ref{Ren} we obtain the renormalized spectrum and study its heavy-mass limit. We present our conclusions in Section~7.

%%%%%%%%%%%%%%%%%%%%%%%%%%%%%%%%%%%%%%
\section{Interaction Hamiltonians and Mode Functions}
\label{prelim}

Here we present our setup including the interaction Hamiltonians and the mode functions in DR scheme.

We consider a real scalar field $\chi$ of mass $m$ and with the standard kinetic term (i.e. with sound speed $c_s=1$)  which is minimally coupled to gravity. Our main goal is to investigate the effects of mass on the tensor power spectrum at one-loop order. To simplify the analysis, we approximate the inflationary background by an exact dS spacetime with the constant Hubble rate $H$. We treat the spectator as having no classical background value and neglect its backreaction on the prescribed dS geometry. In particular, we calculate the direct tensor correction at fixed $H$, rather than the indirect correction due to a change in the background energy density. The spectator is decoupled from the dynamics of the inflaton field, except through gravity. 

To properly take into account the renormalization, we employ the DR scheme in which the four-dimensional spacetime is extended 
to a $D$-dimensional background with $D-1$ spatial directions, where $D=4+\delta$. The action in the $D$-dimensional dS background is given by, omitting the sector responsible for supporting the background,
\ba
\label{action1}
S=  \int d^D x\, \sqrt{-g} \Big( \frac{1}{2} \mu^{D-4} M_P^2 R - \frac{1}{2} g^{\mu \nu} \partial_\mu \chi \partial_\nu \chi - \frac{1}{2} m^2 \chi^2 \Big) \, ,
\ea
Here $M_P$ is the four-dimensional reduced Planck mass and $\mu$ is the DR scale. The factor $\mu^{D-4}$ gives the coefficient of $R$ its required mass dimension $D-2$. We keep the associated factor $\mu^{4-D}$ of each tensor propagator explicit in the in-in integrals below. The interaction between the graviton and the scalar field originates from the kinetic term, the second term in the above action. 

 The background $D$-dimensional dS metric takes the following form,
\ba
\label{metric1}
ds^2 = a(\tau)^2 \Big( -d \tau^2 + \sum_{i=1}^{D-1} (d x^i)^2   \Big) \, ,
\ea
in which $a(\tau)$ is the scale factor and $\tau$ is the conformal time which in  the dS approximation are related to each other via $a H \tau =-1$. In the metric 
(\ref{metric1}), the spatial directions $ d x^i$ are in $D-1$ dimensions, $i=1,..., D-1$.  

The tensor perturbations are encoded in $g_{ij}$ as follows,
\ba
g_{ij}= a(\tau)^2 \big(  \delta_{ij} +\gamma_{ij} +\frac{1}{2}\gamma_{i \ell} \gamma_{\ell j} + ...      \big) \, ,
\ea
in which $\gamma_{ij}$ are transverse and traceless, $\gamma_{i}^i= \partial_{i} \gamma^{ij}=0$ where the indices on $\gamma_{ij}$ are raised and lowered by $\delta_{ij}$.  
 Tracelessness fixes the volume element in the exponential parametrization $g_{ij}=a^2(e^\gamma)_{ij}$, since $\det(e^\gamma)=e^{\mathrm{Tr}\,\gamma}=1$. Consequently, $\sqrt{-g}=a^D$ in the pure tensor sector, and neither the scalar mass term nor its time-derivative term generates a direct tensor--scalar vertex. The relevant interactions therefore arise solely from the spatial gradient term. 

The inverse metric  $g^{ij}$ is given by,
\ba
g^{i j}= a^{-2} \big( \delta^{ij} -\gamma_{ij} + \frac{1}{2 }\gamma_{i \ell} \gamma_{\ell j}  + ... \big) \, .
\ea
Since the relevant interactions contain no time derivatives of the fields, the interaction Hamiltonian is minus the corresponding interaction Lagrangian integrated over space. Correspondingly, the interaction Hamiltonians between the $\chi$ field and the tensor perturbations are given by,
\ba
\label{H3}
{\bf H_3} = -\frac{1}{2} a^{D-2} \int d^{D-1} {\bf x}  \gamma_{i j} \partial_i \chi \partial_j \chi \, ,
\ea
and
\ba
\label{H4}
{\bf H_4} = \frac{1}{4} a^{D-2} \int d^{D-1} {\bf x}  \gamma_{i \ell} \gamma_{\ell j} \partial_i \chi \partial_j \chi \, . 
\ea

To calculate the effects of massive field on the spectrum of the tensor perturbations, we need the mode functions of both $\chi$ and tensor perturbations in the $D$-dimensional background. Let us start with the mode function of scalar perturbations which is easier. Defining the canonically normalized perturbations,
\ba
\sigma(x^\mu) \equiv a(\tau)^{\frac{D-2}{2}} \chi(x^\mu) \, ,
\ea
the action of the scalar perturbations takes the following diagonal form \cite{Firouzjahi:2023wbe, Firouzjahi:2024faf},
\ba
\label{Action01}
S=\frac{1}{2} \int d \tau d^{D-1} {\bf x}\left[(\sigma^{\prime})^{2}-(\nabla\sigma)^2+\left(\frac{(D-4)(D-2)}{4}\big(\frac{a^{\prime}}{a}\big)^2+\frac{D-2}{2} \frac{a^{\prime \prime}}{a}-m^2 a^2\right)\sigma^2\right] ,
\ea
with primes denoting $\tau$ derivatives.

To impose the Bunch--Davies condition mode by mode, we write the canonical field $\sigma$ in Fourier space, 
\begin{equation}
\label{quantized-sigma}
\sigma\left(x^\mu\right)=\int \frac{d^{D-1} \mathbf{k}}{(2 \pi)^{\frac{(D-1)}{ 2}}}\left(\sigma_k(\tau) e^{i \mathbf{k}\cdot\mathbf{x}} a_{\mathbf{k}}+\sigma^*_k(\tau) e^{-i \mathbf{k} \cdot \mathbf{x}} a_{\mathbf{k}}^{\dagger}\right)\,,
\end{equation}
where $\sigma_k(\tau)$ is the scalar mode function. Canonical quantization gives the commutator,
\begin{equation}
\label{Noncommutative}
\left[a_{\mathbf{k}}, a_{\mathbf{k^\prime}}^{\dagger}\right]=\delta^{D-1}(\mathbf{k}-\mathbf{k^\prime})\,.
\end{equation}

The equation of motion governing the dynamics of the  mode function is given by, 
\begin{equation}
\label{EquationofMotion}
\sigma_k^{\prime \prime}(\tau)+\left[k^2+ \frac{1}{\tau^2} \Big(
\frac{m^2}{H^2 } -\frac{D(D-2)}{4} \Big) \right] \sigma_k(\tau)=0\,.
\end{equation}
This is the Mukhanov-Sasaki-type mode equation in a $D$-dimensional dS background. 

The Bunch--Davies condition selects the Hankel function of the first kind in the solution of Eq.~\eqref{EquationofMotion}.
\begin{equation}
\label{chi-k}
\chi _k(\tau) = a^{\frac{{2 - D}}{2}}{\sigma _k}(\tau ) = {( - H\tau )^{\frac{{D - 1}}{2}}}{\left( {\frac{\pi }{{4H}}} \right)^{\frac{1}{2}}} e^{\frac{i \pi}{2}(n_D+\frac{1}{2})}
H_{n_D} ^{(1)}( - k\tau ){\mkern 1mu}\,,
\end{equation}
in which the index $n_D$ is defined via 
\begin{equation}
\label{n-00}
{{ n_D  \equiv  \frac{1}{2}{\mkern 1mu} \sqrt {(D-1)^2 - 4 \beta^2}\, , \quad \quad
\beta \equiv \frac{m}{H} }}\, .
\end{equation}
We denote the four-dimensional value by $n\equiv n_{D=4}=\sqrt{9/4-\beta^2}$. For real $D$ near four, $n_D$ is real for $0\leq\beta\leq(D-1)/2$ and purely imaginary above this threshold, with the branch chosen to have non-negative imaginary part. In particular, for a massless field we obtain $n_D=(D-1)/2$, which for $D=4$ yields $n=3/2$.
The phase in Eq.~\eqref{chi-k} is fixed by the Bunch--Davies condition $\sigma_k\to e^{-ik\tau}/\sqrt{2k}$ as $-k\tau\to\infty$. For imaginary $n_D$ it is not a pure phase: its modulus squared is $e^{-\pi\operatorname{Im}n_D}$. This factor is essential for the normalization of heavy-field modes. In the analysis below we first use real $n_D$ where convenient and extend the resulting expressions by analytic continuation in the mass parameter, retaining the Bunch--Davies normalization.

For the minimally coupled massless scalar, the undifferentiated two-point function has an infrared zero-mode problem in exact dS~\cite{Allen}. In our calculation the scalar fields enter through spatial derivatives. The massless result is defined by the limit $m\to0$ of these infrared-safe loop contributions, rather than by assuming a de Sitter-invariant two-point function for the undifferentiated massless field. 

The tensor perturbation in $D$ dimensions is expanded as follows,
\begin{equation}
\label{tensor-quantized}
\gamma_{ij}(x^\mu)=\mu^{(4-D)/2}\int \frac{d^{D-1} \mathbf{k}}{(2 \pi)^{\frac{(D-1)}{ 2}}}
\sum_\lambda e^{i \mathbf{k}\cdot\mathbf{x}}   \epsilon^\lambda_{ij}(\bfk) 
\gamma^\lambda_\bfk(\tau)  , \quad \quad 
\gamma^\lambda_\bfk(\tau) \equiv  {\gamma_k(\tau)} b^{\lambda }_{\mathbf{k}}+{\gamma_k(\tau)}^*  {b^{\lambda \dagger}_{\mathbf{-k}}} \, ,
\end{equation}
in which $b^{\lambda \dagger}_{\bfk}$ and $b^{\lambda}_{\bfk}$ are the corresponding creation and annihilation operators and $\epsilon^\lambda_{ij} (\bfk)$ is the polarization tensor which satisfies the following conditions,
\ba
\label{pol-cond}
\epsilon^\lambda_{ij} (\bfk)^*= \epsilon^\lambda_{ij} (-\bfk), \quad \quad
\epsilon^\lambda_{ij} (\bfk)  \epsilon^{\lambda'}_{ij} (\bfk)^* = \delta^{\lambda \lambda'} \, .
\ea
Note that in this notation $\gamma^\lambda_\bfk(\tau)$ is a quantum operator which should not be confused with the mode function $\gamma_k(\tau)$. In the correlators below, $\gamma^s(\bfk,\tau)$ denotes the physical Fourier coefficient $\mu^{(4-D)/2}\gamma^s_\bfk(\tau)$ in Eq.~\eqref{tensor-quantized}; the constant DR factor is therefore included in the correlator, not in the mode function $\gamma_k$.
Imposing the transverse and traceless conditions, there are a total of $N_D=D(D-3)/2$ degrees of freedom in tensor perturbations in $D$ dimensions. 

The tensor quadratic action is given by,
\begin{equation}
\label{tensor-quadratic-action}
S_\gamma^{(2)}=\frac{M_P^2\mu^{D-4}}{8}\int d\tau\,d^{D-1}{\bf x}\,a^{D-2}\left[(\gamma'_{ij})^2-(\partial_\ell\gamma_{ij})^2\right] \, .
\end{equation}
With the normalization in Eq.~\eqref{pol-cond}, the canonically normalized mode is 
$\frac{M_P}{2}\mu^{\frac{D-4}{2}}a^{\frac{D-2}{2}}$ 
times the physical tensor mode and satisfies Eq.~\eqref{EquationofMotion} with $m=0$. The tensor creation and annihilation operators satisfy the same commutation relation as in Eq.~\eqref{Noncommutative}, with an additional factor $\delta^{\lambda\lambda'}$. For convenience, we strip off the constant factor $\mu^{(4-D)/2}$ from the physical tensor mode and denote the remaining mode function by $\gamma_k(\tau)$ in the following calculations. The overall factor is displayed explicitly in Eq.~\eqref{tensor-quantized}; each tensor contraction thus supplies $\mu^{4-D}$. 

Imposing the Bunch--Davies initial condition gives
\begin{equation}
\label{gamma-k}
\gamma _k(\tau)  = \frac{2}{M_P}{( - H\tau )^{\frac{{D - 1}}{2}}}{\left( {\frac{\pi }{{4H}}} \right)^{\frac{1}{2}}} {{e^{\frac{i \pi}{2}  (\nu + \frac{1}{2})} }}
H_\nu ^{(1)}( - k\tau ){\mkern 1mu}\,,
\end{equation}
in which the index $\nu$ is now given by $\nu= \frac{D-1}{2}$. In particular, note that   for non-zero $\beta$, $n_D \neq \nu$ while the two indices equal only when 
$\beta=0$. This is easily understood noting that the tensor perturbations in GR are massless. The fact that $n_D \neq \nu$ is one of the main technical difficulties in dealing with the in-in integrals in the following analysis. In comparison, in the analysis of \cite{Ballesteros:2024qqx} and \cite{Braglia:2025cee} this difficulty does not appear because $\beta=0$ and  $n_D=\nu= \frac{D-1}{2}$. 

As a check of the normalization, in four dimensions the late-time tensor mode satisfies $|\gamma_k|^2=2H^2/(M_P^2 k^3)$. With two polarizations, the tree-level power spectrum is therefore $\calP_{\gamma\,{\rm tree}}=2H^2/(\pi^2 M_P^2)$. This is the polarization-summed convention used for the loop corrections below.

%%%%%%%%%%%%%%%%%%%%%%%%%%%%%%%%%%%%%%%

\begin{figure}[t]
\vspace{-0.5cm}
\begin{center}
	\includegraphics[scale=0.5]{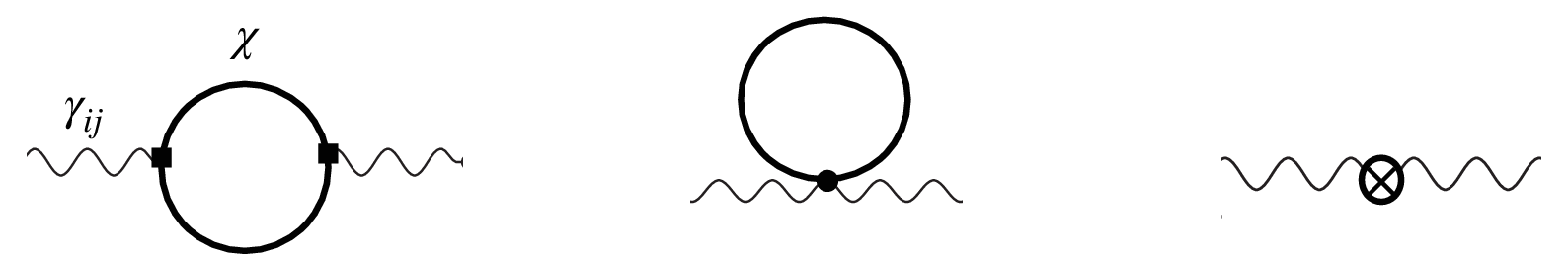}
	\end{center}
	%\vspace{-3cm}
\caption{ The Feynman diagrams   for the one-loop corrections from the cubic Hamiltonian (left), the quartic Hamiltonian (middle) and the 
counterterms (right). Note that the counterterms contain three individual terms 
as given in Eq. (\ref{H-ct}). 
\label{Feynman}
}
%\vspace{2cm}
\end{figure}
%%%%%%%%%%%%%%%%%%%%%%%%%%%%%%%%

%%%%%%%%%%%%%%%%%%%%%%%%%%%%%%%%%%%%%%%%

\section{Loop Corrections from Quartic Hamiltonian }
\label{quartic}

To calculate the loop corrections from the $\chi$ field to the tensor power spectrum we use the perturbative in-in formalism \cite{Weinberg:2005vy}. We need both cubic and quartic Hamiltonians ${\bf H_3}$ and ${\bf H_4}$ for the one-loop corrections as demonstrated in Feynman diagrams in Fig. \ref{Feynman}. 
The in-in analysis associated to  ${\bf H_4}$ in the middle panel of Fig. \ref{Feynman}   involves a single vertex and a single time integral. Therefore,  it is much easier to handle analytically than the corrections induced from 
${\bf H_3}$ in the left panel of Fig.  \ref{Feynman},  involving nested time integrals with two vertices.  

%%%%%%%%%%%%%%%%%%%%%%%%%%%%%%%%%
\subsection{In-In integral}
\label{sec:quartic-setup}

 We calculate the loop correction from the quartic Hamiltonian in Eq.~\eqref{H4}. The scalar loop momentum is $\bfp$ and the external tensor momenta are $\bfk$ and $\bfk^\prime$. The tensor correlator is evaluated at the observation time $\tau=\tau_0<0$, which approaches the future boundary of dS in the late-time limit.  We keep $\tau_0$ finite during the integration and take $-k\tau_0\to0$ at fixed $k>0$ at the end.

 The first-order contribution from the quartic Hamiltonian  is
\ba
\big\langle \gamma^{s_1}(\bfk, \tau_0) \gamma^{s_2}(\bfk', \tau_0)  
\big\rangle_{\bf {H_4}} 
= - 2 \mathrm{Im} \int_{{-\infty_{\rm BD}}}^{\tau_0} d \tau \big \langle 
{\bf H_4(\tau)} {\gamma^{s_1}(\bfk,\tau_0)} \gamma^{s_2}(\bfk', \tau_0)
\big\rangle\, .
\ea
Using the mode function decompositions in Fourier space given in Eqs.
(\ref{quantized-sigma}) and (\ref{tensor-quantized}) and the normalization properties of the polarization tensors, we obtain 
\ba
\label{H4-inin}
\big\langle {\gamma^{s_1}(\bfk,\tau_0)\gamma^{s_2}(\bfk',\tau_0)}  
\big\rangle_{\bf {H_4}}  &=& - {\delta^{(D-1)}(\bfk+\bfk')} 
\mu^{2(4-D)}\times \nonumber\\ 
&&
\mathrm{Im}\Big[ {\mathsf E_{ij}^{s_1s_2}(\bfk)}  
\int \frac{d^{D-1} \bfp}{(2 \pi)^{D-1}}\,  p_i p_j \, {\cal I}_4({p;k,\tau_0}) \Big] \, ,
\ea
where the two assignments of the external tensors give,
\ba
{\mathsf E_{ij}^{s_1s_2}(\bfk)
          =\tfrac12\big[  \epsilon^{s_1}_{i \ell }(-\bfk) \epsilon^{s_2}_{\ell j}(\bfk)+ {\epsilon^{s_2}_{i \ell }(\bfk)\epsilon^{s_1}_{\ell j}(-\bfk)} \big]}\, ,
\ea
 and the time integral is,
\ba
{\cal I}_4({p;k,\tau_0})  \equiv \int_{{-\infty_{\rm BD}}}^{\tau_0} d \tau a(\tau)^{D-2} 
\big | \chi_p(\tau) \big|^2 
\Big( {\gamma_k(\tau)^2[\gamma_k^*(\tau_0)]^2} \Big) \, .
\ea
Note that the two tensor contractions supply $\mu^{2(4-D)}$ in Eq. (\ref{H4-inin}), with $\mu$ the dimensional regularization scale. The imaginary part represents the difference of the two in-in boundary values, with conjugate Bunch--Davies prescriptions. %{Whenever an imaginary part is written inside a time integral, the two conjugate terms carry their respective Bunch--Davies prescriptions.}

Since $\mathcal I_4$ depends on $\bfp$ only through $p$, the $O(D-1) $ rotational invariance gives, 
\ba
\int \frac{d^{D-1} \bfp}{(2 \pi)^{D-1}}\,  p_i p_j \, {\cal I}_4({p;k,\tau_0}) = 
\frac{\delta_{ij}}{D-1}  \int \frac{d^{D-1} \bfp}{(2 \pi)^{D-1}}\,   p^2 \, {\cal I}_4({p;k,\tau_0}) \, .
\ea

Using this identity in Eq.~\eqref{H4-inin} and contracting the polarization tensors with Eq.~\eqref{pol-cond}, we obtain,
\ba
\label{H4-inin1}
\big\langle \gamma^{s_1}(\bfk, \tau_0) \gamma^{s_2}(\bfk', \tau_0)  
\big\rangle_{\bf {H_4}}^\prime = -\frac{\delta^{s_1 s_2}}{D-1}\,{\mu^{2(4-D)}}  \int \frac{d^{D-1} \bfp}{(2 \pi)^{D-1}}\,   p^2 \, \mathrm{Im} \big[ {\cal I}_4({p;k,\tau_0}) \big] \, ,
\ea
in which $\langle ... \rangle^\prime$ means we have discarded the common factor 
${\delta^{(D-1)}(\bfk+\bfk')}$.

To proceed further, we use the  $O(D-1)$ rotation invariance  to decompose the $\int d^{D-1} \bfp$ integral into $\int d p p^{D-2} \int d \Omega_{D-2}$ where $d\Omega_{D-2}$ is the volume element of the unit sphere $S^{D-2}$,
\ba
\int d \Omega_{D-2} = V_{D-2}= 
\frac{2 \pi^{\frac{D-1}{2}}}{\Gamma(\frac{D-1}{2})} \, .
\ea
In general, $V_j$ denotes the area of the unit sphere $S^j$, analytically continued in $j$.

Plugging these results in  Eq. \eqref{H4-inin1} yields, 
\ba
\label{H4-inin2a}
\big\langle \gamma^{s_1}(\bfk, \tau_0) \gamma^{s_2}(\bfk', \tau_0)  
\big\rangle_{\bf {H_4}}^\prime  &=& -\frac{\delta^{s_1 s_2} V_{D-2}}{D-1} \mu^{2(4-D)}  \int_{{-\infty_{\rm BD}}}^{\tau_0} d \tau a(\tau)^{D-2}  
\\ &&
\times \int_0^{\infty} \frac{d p}{( 2 \pi)^{D-1}} \, p^D \big | \chi_p (\tau) \big|^2  
\mathrm{Im} \big[  {\gamma_k(\tau)^2[\gamma_k^*(\tau_0)]^2} \big] .
\nonumber
\ea
The above equation is general, valid to calculate the one-loop correction from the quartic Hamiltonian in  any spatially flat, homogeneous background with $O(D-1)$ symmetry. 
 We now apply it to the de Sitter background.

%%%%%%%%%%%%%%%%%%%%%%%%%%%%%%%%%%%%%
\subsection{dS background with the full Bunch--Davies time integral}
\label{dS-quartic-BD}

We now calculate the quartic loop correction in the dS background, starting from Eq.~\eqref{H4-inin2a}. We keep the observation time $\tau_0$ finite in the in-in integral and take $x=-k\tau_0\ll1$ at the end. 

Upon inspection of Eq.~\eqref{H4-inin2a} we observe that it consists of two separate integrations. One integral is over the loop momentum $p$ and the other integral is over the evolution time $\tau$. They are 
separable and can be taken independently. 

Let us start with the momentum integral as follows, 
\begin{equation}
 Q_D \equiv \frac{V_{D-2}}{ (D-1)(2\pi)^{(D-1)} a(\tau)^2}
       \int_0^\infty dp\,p^D |\chi_p(\tau)|^2 \, ,
 \label{H4-BD-grad}
\end{equation}
where we have pulled out the factor $a(\tau)^{-2}$ for later convenience. 
Defining the dimensionless variable $z=-p \tau$ and using the mode function Eq.~\eqref{chi-k}, one can check that $Q_D$ is independent of time and cast into, 
\begin{equation}
 \frac{Q_D}{H^D}=\frac{\pi V_{D-2}}{4 (D-1)(2\pi)^{D-1}}
 \int_0^\infty dz\,z^D H^{(1)}_{n_D}(z)H^{(2)}_{n_D}(z).
 \label{H4-BD-radial}
\end{equation}
For imaginary $n_D$ the product of Hankel functions includes the Bunch--Davies normalization implicit in $e^{-\pi\operatorname{Im} n_D}|H^{(1)}_{n_D}|^2$.

Fortunately, the radial integral has the exact dimensionally continued value\footnote{We use Maple software to calculate this integral.}
\begin{equation}
 \frac{Q_D}{H^D}=
 \frac{\Gamma(-D/2)}{2(4\pi)^{D/2}}
 { \frac{\Gamma\!\left(\frac{D+1}{2}+n_D\right)
       \Gamma\!\left(\frac{D+1}{2}-n_D\right)}
      {\Gamma(\tfrac12+n_D)\Gamma(\tfrac12-n_D)} .}
 \label{H4-BD-qd-exact}
\end{equation}

Now we move to the remaining integral in Eq.~\eqref{H4-inin2a} over $\tau$. 
 Since $Q_D$ is constant, it factors out of the time integral. With $x=-k\tau_0>0$, the remaining time kernel integral is, 
\ba
 \mathcal T_D(x) \equiv\operatorname{Im}\Big[
 \gamma_k^*(\tau_0)^2\int_{-\infty_{\rm BD}}^{\tau_0}
       d\tau\,a^{D}(\tau)\gamma_k(\tau)^2\Big],
 \label{H4-BD-time-kernel}
\ea 
 We present the details of calculating $ \mathcal T_D(x)$ in 
Appendix~\ref{app:quartic-time}, where it is shown that 
\begin{equation}
 \mathcal T_D(x)=\frac{C_k^2x^{D-1}}{\nu M_P^2H^2}
                    \partial_\nu|H_\nu^{(1)}(x)|^2 ,\qquad C_k^2=\frac{\pi}{H M_P^2}\big(\frac Hk\big)^{D-1} \, ,
 \label{H4-BD-direct-exact}
\end{equation}
where the derivative acts only on the Hankel order, with $x$ and $D$ held fixed.  For $\nu$ near $3/2$, the leading small-$x$ behavior is
\ba
 |H_\nu^{(1)}(x)|^2
 =\frac{\Gamma(\nu)^2}{\pi^2}\big(\frac2x\big)^{2\nu}
      \big(1+O(x^2)\big),
 \label{H4-BD-direct-asymptotic}
\ea
yielding, 
\begin{equation}
 \partial_\nu |H_\nu^{(1)}(x)|^2
 =
 \frac{\Gamma(\nu)^2}{\pi^2}
 \big(\frac{2}{x}\big)^{2\nu}
 \Big[ 2\big(\psi(\nu)+\ln\frac{2}{x}\big)
   +O\!\left(x^2|\ln x|\right)
 \Big].
\end{equation}
The digamma function comes from differentiating $\Gamma(\nu)^2$,
and the logarithm comes from differentiating $(2/x)^{2\nu}$.
Setting $\nu=(D-1)/2$ after differentiation, the factor
$x^{-2\nu}$ cancels the explicit $x^{D-1}$ in
Eq.~\eqref{H4-BD-direct-exact}. Substituting the mode normalization
then gives
\begin{equation}
 \mathcal T_D(x)
 = \frac{2^{D+1}\Gamma\!\left(\frac{D-1}{2}\right)^2}
      {\pi(D-1)}
 \frac{H^{D-4}}{M_P^4 k^{D-1}}
 \Big[L_D+O\!\left(x^2|\ln x|\right)\Big],
 \label{TauD-eq}
\end{equation}
where,
\ba
L_D\equiv N+\ln 2+\psi\big(\frac{D-1}{2}\big),
 \qquad N\equiv-\ln x . 
\ea
 Note that this is the first place we observe the secular growth on superhorizon scale 
controlled by the number of e-folds $N$ since horizon exit.

Combining the two integrals in Eq.~\eqref{H4-inin2a}, the loop correction for a given polarization is therefore, 
\ba
\Delta\big\langle \gamma^{s_1}(\mathbf k,\tau_0)
                 \gamma^{s_2}(\mathbf k',\tau_0)\big\rangle'_{\bf{H_4}}
 =-\delta^{s_1s_2}\mu^{2(4-D)}Q_D\,\mathcal T_D(x).
 \label{H4-BD-time-correlator}
\ea 

The dimensionless polarization-summed power is obtained by multiplying the stripped correlator per polarization in Eq. (\ref{H4-BD-time-correlator})
by $N_D V_{D-2} k^{D-1}/(2\pi)^{D-1}$, where $N_D=D(D-3)/2$ is the number of independent polarizations in $D$-dimensional spacetime. 
Combining Eqs.~\eqref{H4-BD-time-correlator}, (\ref{TauD-eq}) and \eqref{H4-BD-qd-exact} the dimensionless power spectrum at leading order in the late-time expansion is given by,
\ba
 \hspace{-4mm}\Delta\mathcal P_{\gamma\,H_4}
 &=&-\frac{N_D V_{D-2} k^{D-1}}{(2\pi)^{D-1}}
   \mu^{2(4-D)} Q_D\,\mathcal T_D(x)
   \nonumber\\
 &=&\frac{-H^4}{M_P^4}\Big(\frac{H}{\mu}\Big)^{2\delta}
   \frac{2D(D-3) \Gamma\!\left(\frac{D-1}{2}\right)\, 
         \Gamma\!\left(\frac {-D}{2}\right)}
        {(D-1)\pi^{\frac{D+1}{2} }(4\pi)^{\frac{D}{2}}} 
   %\nonumber\\[-2pt]
 %&\quad\times
   \frac{
    \Gamma\!\left(\frac{D+1}{2}+n_D\right)
    \Gamma\!\left(\frac{D+1}{2}-n_D\right)}
   {\Gamma\!\left(\frac12+n_D\right)
    \Gamma\!\left(\frac12-n_D\right)} L_D \, .
  % \Big[L_D+O\!\left(x^2|\ln x|\right)\Big] .
 \label{H4-BD-power}
\ea
With $\delta=D-4$, the ultraviolet pole is carried by $\Gamma(-D/2)$ from the scalar momentum integral. The $D$ dependence of the remaining factors, including $L_D$, must be retained through first order in $\delta$ when extracting the finite term.

To read off the pole and the finite terms of Eq. (\ref{H4-BD-power}), we recall the four-dimensional scalar index introduced in Section~\ref{prelim},
\ba
n= n_{D=4}=  \sqrt{\frac{9}{4}-  \beta^2}
\ea
and define the symmetric digamma combination needed for the dimensional expansion,
\ba
 S(n)=\tfrac12\Big[\psi(\tfrac12+n)+\psi(\tfrac12-n)\Big].
 \label{H4-BD-digamma}
\ea
Expanding Eq.~\eqref{H4-BD-power} about $D=4+\delta$ at fixed $\beta=m/H$ and fixed $x=-k\tau_0$, and retaining the leading superhorizon terms, we obtain
\ba
 \hspace{-4mm} \Delta\mathcal P_{\gamma\,H_4}
 &=&\frac{H^4 L_4}{12\pi^4 M_P^4}
   \frac{\beta^2(\beta^2-2)}{\delta} 
   \nonumber\\
 %&\qquad &+L_4
 &+& \frac{H^4 \beta^2(\beta^2-2) L_4}{12\pi^4 M_P^4} \Bigg[ 
     S(n)+\ln\!\frac{H^2}{4\pi\mu^2}+\frac{7}{6}
     - \frac{1}{\beta^2-2}
    + \frac{1}{L_4}\big(\frac{\pi^2}{4}-2\big)
 \Bigg]+O(\delta).
 \label{H4-BD-finite}
\ea
The ultraviolet pole is proportional to $\beta^2(\beta^2-2)L_4$.
The finite term independent of $L_4$ comes from the
$O(\delta)$ part of $L_D$ multiplying this pole. Here
$L_4\equiv N+2-\gamma_{\rm E}-\ln 2$, so the $N$ dependence of the
quartic diagram resides entirely in the terms proportional to $L_4$.

For $\beta>3/2$, the two arguments of the digamma functions in
$S(n)$ are complex conjugates, and the result remains real.
At $\beta^2=0$ and $\beta^2=2$, the product
$\beta^2(\beta^2-2)S(n)$ is evaluated by continuity. More specifically, 
\begin{equation}
 \lim_{\beta\to0}\beta^2(\beta^2-2)S(n)=3,
 \qquad
 \lim_{\beta^2\to2}\beta^2(\beta^2-2)S(n)=-1 .
\end{equation}

Below, we consider the massless limit and heavy limit separately. 
In the massless limit with  $\beta\to0$,  the quartic correction becomes
\begin{equation}
 \left.\Delta\mathcal P_{\gamma\,H_4}\right|_{\beta=0}
 =\frac{H^4 L_4}{4\pi^4M_P^4} .
 \label{H4-BD-massless}
\end{equation}
Interestingly, in the massless limit, the quartic contribution is finite and has no $1/\delta$ pole, in agreement with the result of
Ref.~\cite{Ballesteros:2024qqx}. In addition, our result agrees with their result on the dependence on the secular growth term $N$. However, there is a mismatch in the finite term due to the additional term 2 in our parameter 
$ L_4=  (N-\gamma_{\rm E}-\ln 2)+2$.

At the other zero of the pole, $\beta^2=2$, Eq.~\eqref{H4-BD-finite} gives $\left.\Delta\mathcal P_{\gamma H_4}\right|_{\beta^2=2}=-H^4 L_4/(4\pi^4 M_P^4)$. The equality of the four-dimensional mode functions to those of a massless conformally coupled scalar does not imply equality of the interaction Hamiltonians: our scalar is minimally coupled.

On the other hand, for a heavy field with $\beta\gg1$ and imaginary $n$, the digamma expansion gives $S(i |n|)=\ln|n|-1/(24|n|^2)+O(|n|^{-4})=\ln\beta-7/(6\beta^2)+O(\beta^{-4})$. Correspondingly, the leading term in quartic loop correction is given by, 
\begin{equation}
 \Delta\mathcal P_{\gamma\,H_4}\simeq
 \frac{m^4  L_4}{12\pi^4M_P^4}
 \Big[ \frac1\delta+\ln\frac{mH}{4\pi\mu^2}
                  +\frac76+\frac{1}{L_4} \Big(\frac{\pi^2}{4}-2 \Big) \Big],
 \qquad m\gg H .
 \label{H4-BD-heavy}
\end{equation}
The $m^4$ terms here belong to the isolated quartic diagram.
As we shall see in the next section, the static part of the cubic
response cancels the entire leading late-time quartic contribution
at fixed $D$, including the $m^4$ terms in Eq.~\eqref{H4-BD-heavy}.

%%%%%%%%%%%%%%%%%%%

\section{ Loop Corrections from Cubic Hamiltonian}
\label{cubic}

Here we present the analysis of loop corrections from cubic Hamiltonian $\mathbf H_3$ Eq.~(\ref{H3}). As in Section~\ref{quartic}, $\bfk$ is external and $\bfp$ is the independent loop momentum. Furthermore, $\mathbf q=\bfk-\bfp$ and $q=|\mathbf q|$. We keep both scalar momenta, the full tensor modes at the two vertices, and a finite observation time $\tau_0$.

%%%%%%%%%%%%%%%%%%%
\subsection{Nested Integrals}

 At second order in $\mathbf H_3$, the connected in-in contribution splits into three terms,
\begin{align}
 \langle \mathcal{O}\rangle_{{\bf H}_3}
 &=\langle \mathcal{O}\rangle_{(2,0)}+\langle \mathcal{O}\rangle_{(1,1)}
   +\langle \mathcal{O}\rangle_{(0,2)},\qquad
 \mathcal{O}=\gamma^{s_1}(\bfk,\tau_0)\gamma^{s_2}(\bfk',\tau_0).
 \label{eq:cubic-contour-split}
\end{align}
where, 
%{ where the vertices to the left and right of $O$ carry conjugate Bunch--Davies prescriptions,}
\begin{align}
 \langle \mathcal{O}\rangle_{(2,0)}
 &=-\int_{{-\infty_{\rm BD}}}^{\tau_0}d\tau_1
       \int_{{-\infty_{\rm BD}}}^{\tau_1}d\tau_2\,
       \langle {\bf H}_3(\tau_2){\bf H}_3(\tau_1) \mathcal{O}
                              \rangle
   =\langle \mathcal{O}\rangle_{(0,2)}^* ,
 \label{20-int}
\end{align}
and
\begin{equation}
 \langle \mathcal{O}\rangle_{(1,1)}
 =\int_{{-\infty_{\rm BD}}}^{\tau_0}d\tau_1
  \int_{{-\infty_{\rm BD}}}^{\tau_0}d\tau_2\,
  \langle {\bf H}_3(\tau_1) \mathcal{O} {\bf H}_3(\tau_2)
                        \rangle .
 \label{11-int}
\end{equation}

For the connected two-vertex diagram there are two assignments of the external tensors to the vertices and two contractions of the scalar pairs between the vertices. Their multiplicity $2\times2$ cancels the factor $(1/2)^2$ from the two cubic Hamiltonians. Combining the three contour terms, as in \cite{Firouzjahi:2023btw}, we obtain
\begin{align}
 \langle \mathcal{O}\rangle'_{{\bf H}_3}
 &={-2\mu^{2(4-D)}}\delta^{s_1s_2}
 \int_{{-\infty_{\rm BD}}}^{\tau_0} d\tau_1
 \int_{{-\infty_{\rm BD}}}^{\tau_1}d\tau_2 \nonumber\\
 &\quad\times
 \int\frac{d^{D-1}\bfp}{(2\pi)^{D-1}}\,
  |\epsilon_{ij}^{s_1}(\bfk)p_i p_j|^2\,
  \operatorname{Im}[X^*(\tau_2)\mathcal D(\tau_1)] .
 \label{loop-cubic1}
\end{align}
in which $q=|\bfk-\bfp|$ and  the quantities $X(\tau)$ and $\mathcal D(\tau)$ are defined via,
\begin{equation}
 X(\tau)\equiv a(\tau)^{D-2}\gamma_k(\tau)\gamma_k^*(\tau_0)
                 {\chi_p(\tau)\chi_q(\tau)} ,
 \label{X-def}
\end{equation}
and
\begin{equation}
 \mathcal D(\tau)\equiv 2 a(\tau)^{D-2}
            {\chi_p(\tau)\chi_q(\tau)}
             \operatorname{Im}\big[\gamma_k(\tau)\gamma_k^*(\tau_0)\big].
 \label{cubic-time-kernel}
\end{equation}

To proceed further, we need to calculate the following 
angular integral; 
\ba
 Z[F] \equiv {\int d^{D-1}\bfp\,|\epsilon_{ij}^{s_1}(\bfk)p_i p_j|^2
                                  F(p,q)} \, .
 %q=\sqrt{k^2+p^2-2kp u}.
 \label{eq:cubic-angular-Z}
\ea
Let us define $d=D-1$, $u=\hat{\bfp}\cdot\hat{\bfk}$ and $p_\perp=p\sqrt{1-u^2}$.  Using the isotropy of the directions transverse to $\bfk$, one can show that
\begin{equation}
 {\int d\Omega_{d-2}\,\hat n_i\hat n_j\hat n_m\hat n_n
 =\frac{V_{d-2}}{(d-1)(d+1)}
  \big(\Pi_{ij}\Pi_{mn}+\Pi_{im}\Pi_{jn}+\Pi_{in}\Pi_{jm}\big)},
 \label{cubic-transverse}
\end{equation}
where $\hat{\mathbf n}=\mathbf p_\perp/p_\perp$ and $\Pi_{ij}\equiv\delta_{ij}-\hat k_i\hat k_j$. For two polarization tensors the contraction in Eq.~\eqref{cubic-transverse} gives $2V_{d-2}\delta^{s_1s_2}/[(d-1)(d+1)]$ by Eq.~\eqref{pol-cond}. The Kronecker delta has already been extracted in Eq.~\eqref{loop-cubic1}; for a fixed polarization the angular integral is therefore
\begin{equation}
 {Z[F]=\frac{2V_{d-2}}{(d-1)(d+1)}
  \int_0^\infty dp\,p^{d+3}
    \int_{-1}^1du\,(1-u^2)^{(d+1)/2}
                   F\big(p,\sqrt{k^2+p^2-2kp u}\big)}.
 \label{cubic-weighted}
\end{equation}

Substituting this result into Eq.~\eqref{loop-cubic1} gives,
\begin{align}
 \langle \mathcal{O}\rangle'_{{\bf H}_3}
 &={-\frac{4\delta^{s_1s_2}\mu^{2(4-D)}V_{D-3}}
                       {(2\pi)^{D-1} D (D-2)}}
   \int_{-\infty_{\rm BD}}^{\tau_0}d\tau_1
   \int_{-\infty_{\rm BD}}^{\tau_1}d\tau_2 \nonumber\\
 &\quad\times {\int_0^\infty dp\,p^{D+2}
       \int_{-1}^1 du\,(1-u^2)^{D/2}}\,
       \operatorname{Im}[X^*(\tau_2)\mathcal D(\tau_1)] .
 \label{loop-cubic2}
\end{align}

%%%%%%%%%%%%%%%%%%%%%%%%%%%%%%%%%%
\subsection{In-in integrals and the bare cubic correction}
\label{sec:cubic-inin-eval}

Our goal is to calculate the nested integrals in Eq.~\eqref{loop-cubic2}, keeping $x=-k\tau_0$ finite. This analysis is significantly more complicated than the corresponding analysis associated with the quartic integral studied in the previous section. We present the technical details
of this analysis in Appendix~\ref{app:cubic-inin} and here present the
final results in $D$ dimensions, at leading order in the late-time expansion.

Unlike the quartic case, the two time integrations are coupled through the scalar modes at both vertices. To reduce them to a single time integral, we use the tensor Green function and the tensor wave operator. As shown in Appendix~\ref{app:cubic-inin}, this reduction introduces a derivative with respect to the tensor Hankel order, while keeping the scalar order fixed. We take the late-time limit only after this reduction, keeping $k$ fixed and nonzero. To express the remaining integrals in dimensionless form, we use $z=-p\tau_0$ and $y=-p\tau$, where $\tau$ is the remaining integration time.

Associated with the scalar mode function, let us define
\begin{equation}
 f(z)\equiv e^{i\pi(n_D+1/2)/2}H^{(1)}_{n_D}(z).
 \label{cubic-modes}
\end{equation}
The order derivative acts on two factors: the external tensor norm, giving $2L_D$ as in the quartic calculation, and the leading tensor mode ratio $(z/y)^\alpha$, giving the logarithmic weight $-\ln(y/z)$ when the auxiliary tensor order $\alpha$ is set to $(D-1)/2$. It is therefore useful to separate the two contributions by defining the following scalar integrals,
\begin{equation}
 J_1\equiv\frac{\pi^2 V_{D+2}}{8(2\pi)^{D+3}}
 \int_0^\infty dz\,z^D
 \operatorname{Im}
 \left[f^*(z)^2\int_z^{\infty_{\rm BD}}dy\,y f(y)^2\right] 
 \, ,
 \label{H3-moment-defs}
\end{equation}
and 
\begin{equation}
 J_2 \equiv\frac{\pi^2 V_{D+2}}{8(D-1)(2\pi)^{D+3}}
 \int_0^\infty dz\,z^D
 \operatorname{Im}\left[f^*(z)^2\int_z^{\infty_{\rm BD}}dy\,y f(y)^2
 \ln\frac{y}{z}\right] \, .
\end{equation}
The first integral carries the coefficient of $L_D$, whereas the second is independent of the observation time. The analysis in Appendix~\ref{app:cubic-inin} shows that the total
cubic correction at late times, with the polarization sum included, is obtained to be,
\begin{equation}
 \Delta\mathcal P_{\gamma H_3}
 =\frac{16\pi^2 H^4}{M_P^4 \pi^{\frac{D+1}{2}}}\big(\frac H\mu\big)^{2\delta}
 {D(D-3)\Gamma( \frac{D-1}{2} ) }
 \Big(\frac{2L_D}{D-1}J_1-J_2\Big)  
 \quad \qquad (  x\to0) .
 \label{H3-two-moments}
\end{equation}

Since the scalar moment $Q_D$ is already known from the quartic calculation, we would like to express both integrals in terms of it, rather than evaluate new independent momentum integrals. The Hankel equation and its order derivative allow precisely this reduction.
Evaluating the integrals $J_1$ and $J_2$ in Appendix~\ref{app:cubic-inin} gives
\begin{align}
 J_1&=\frac{Q_D}{8\pi^2H^D}, \label{H3-first-moment}\\
 J_2&=-\frac{1}{(D-1)(D+1)}
   \left[D+2n_D^2\frac{\partial}{\partial\beta^2}\right]J_1 .
 \label{H3-moment-identity}
\end{align}
The mass derivative is at fixed $D$ and $H$. 

The important thing to observe is that $Q_D$ already appears in the quartic integral in the previous section. Substituting $J_1$ in the term proportional to $L_D$ in Eq.~\eqref{H3-two-moments} gives
\begin{equation}
 \left.\Delta\mathcal P_{\gamma H_3}\right|_{J_1}
 =-\Delta\mathcal P_{\gamma H_4}
\end{equation}
with $\Delta\mathcal P_{\gamma H_4}$ given in Eq.~\eqref{H4-BD-power}. This equality holds at leading order in the late-time expansion and before expanding in $\delta$. This shows that the cubic loop corrections contain the negative of the full leading late-time quartic loop correction plus additional terms involving the factor $J_2$
in Eq.~\eqref{H3-two-moments}.

Hence the bare sum follows directly from $Q_D$ and its mass derivative,
\ba
 \Delta\mathcal P_\gamma^{\rm bare}
& \equiv& \Delta\mathcal P_{\gamma H_3} + \Delta\mathcal P_{\gamma H_4} \nonumber\\
 &=& \frac{2H^4}{M_P^4}\left(\frac H\mu\right)^{2\delta}
 \frac{D(D-3)\Gamma((D-1)/2)}{(D-1)(D+1)\pi^{(D+1)/2}}
 \left[D+2n_D^2\frac{\partial}{\partial\beta^2}\right]\frac{Q_D}{H^D}.
 \label{H3-bare-exact}
\ea

Setting $D=4+ \delta$, the pole and finite terms of Eq.~\eqref{H3-bare-exact} can be calculated at fixed $\beta$, retaining the first-order dimensional dependence of the differential operator as well as that of $Q_D$ and the overall normalization, see Appendix~\ref{app:cubic-inin} for details. 

The pole term is obtained to be,
\begin{equation}
 \left.\Delta\mathcal P_\gamma^{\rm bare}\right|_{\rm pole}
 =\frac{H^4}{\pi^4M_P^4}\frac{9-5\beta^2}{120\delta}.
 \label{H3-second-moment}
\end{equation}

On the other hand, the finite term is calculated to be,
\begin{align}
 \left.\Delta\mathcal P_\gamma^{\rm bare}\right|_{\rm finite}
 &=\frac{H^4}{\pi^4M_P^4}\frac{9-5\beta^2}{120}
     \ln\frac{H^2}{4\pi\mu^2}
 \nonumber\\
 &+\frac{H^4}{\pi^4M_P^4}
 \Big[\frac{9-5\beta^2}{120}\big(K(n)+\frac76\big)
 +\frac{\beta^2(\beta^2-2)}{120} n K'(n)
 -\frac{\beta^4}{120}+\frac{\beta^2}{40}+\frac{19}{400}\Big].
 \label{H3-F-closed}
\end{align}
Here, $n=n_{D=4}=\sqrt{9/4-\beta^2}$ as in the previous section, and we introduce the symmetric digamma combination $K(n)$ to express the finite part in a form regular at $\beta^2=0,2$, 
\begin{equation}
 K(n)=\tfrac12\left[\psi(\tfrac52+n)+\psi(\tfrac52-n)\right].
 \label{H3-S5-T5}
\end{equation}
One can check that $K(n)$ is related to  $S(n)$ in Eq.~\eqref{H4-BD-digamma} via the digamma recurrence as follows, 
\begin{equation}
 \beta^2(\beta^2-2)[K(n)-S(n)]=2\beta^2-3.
\end{equation}
This form is understood by continuity at $\beta^2=0,2$. Furthermore, $K(n)$ and $nK'(n)$ remain real for imaginary $n$.

Combining the pole and finite terms, the bare sum
$\Delta\mathcal P_{\gamma H_3}+\Delta\mathcal P_{\gamma H_4}$
is given by,
\ba
 \Delta\mathcal P_{\gamma}^{\rm bare} &=&
\frac{H^4}{\pi^4 M_P^4} \Bigg\{  \frac{9-5\beta^2}{120}
  \Big[\frac{1}{\delta}+ 
 K(n)+\ln\!\frac{H^2}{4\pi\mu^2}+\frac76\Big]
 \nonumber\\
 &+& \frac{\beta^2(\beta^2-2)n}{120}K'(n)
 -\frac{\beta^4}{120}+\frac{\beta^2}{40}+\frac{19}{400}  \Bigg\}
+O(\delta) \, .
\label{H3-bare-sum}
\ea
The terms proportional to $N=-\ln x$ cancel before expanding in $\delta$ and before adding counterterms. The same cancellation removes the finite time-independent term generated by the $O(\delta)$ part of $L_D$ multiplying the scalar pole. The relation between the quartic insertion and the $J_1$ response is consistent with the invariance of the scalar determinant under a constant traceless spatial shear. The $J_2$ term shifts the late-time amplitude, and its remaining, time-independent ultraviolet pole is removed by the local counterterms in Section~\ref{Ren}.

%%%%%%%%%%%%%%%%%%

\section{Counterterms}
\label{count-Ren.}

After obtaining the bare loop corrections from the cubic and quartic Hamiltonians, here we calculate the contributions of the counterterms 
and prepare for the renormalization of the power spectrum in Section~\ref{Ren}.   As usual in QFT analysis, we need the counterterms to  cancel the UV poles and to 
properly renormalize the physical results.

The structures of the possible counterterms required to absorb the UV divergence for tensor power spectrum were studied in detail in  \cite{Ballesteros:2024qqx}.  For a massive scalar, the term $m^2R$ renormalizes the Einstein term. At fourth derivative order the possible contributions include the scalar invariants $R^2, R_{\mu \nu} R^{\mu \nu}, \Box R$ and  $R_{\mu\nu \alpha \beta} R^{\mu\nu \alpha \beta}$. The integrated $\Box R$ term is a total derivative and gives no independent bulk counterterm. The cosmological constant counterterm is treated as part of the background renormalization at fixed $H$.

 On the de Sitter background, the reduced counterterm Hamiltonian for the tensor two-point function takes the form, \cite{Ballesteros:2024qqx},
\ba
\label{H-ct}
H_{\mathrm{ct}} = {\mu^\delta}\int d^{D-1}\bfx  a^{D-2} \Bigg[ C_1 H^2 (\gamma'_{ij})^2 + C_2{H^2}(\partial_k \gamma_{ij})^2 + \frac{C_3}{a^2} \Big( (\partial_k \gamma'_{ij})^2 - ( \partial^2 \gamma_{ij})^2   \Big) \Bigg] \, ,
\ea
in which $C_i$ are dimensionless constants with values chosen to absorb the $1/\delta$  divergent  terms appearing in bare loop corrections  $\Delta \calP_{\gamma \,{\bf H_4} } +\Delta \calP_{\gamma\, {\bf H_3} }$. The Feynman diagram associated to the counterterms is collectively represented in the right panel of Fig. \ref{Feynman}.

Using the counterterm Hamiltonian as given in Eq.~\eqref{H-ct}, the contribution of the right panel of Fig.~\ref{Feynman} is given by
\begin{equation}
\big\langle \gamma^{s_1}(\bfk,\tau_0)\gamma^{s_2}(\bfk',\tau_0)
\big\rangle'_{H_{\rm ct}}
=2\,\operatorname{Im}\!\Big[
\int_{-\infty_{\rm BD}}^{\tau_0}d\tau\,
\big\langle \gamma^{s_1}(\bfk,\tau_0)\gamma^{s_2}(\bfk',\tau_0)
H_{\rm ct}(\tau)\big\rangle' \Big] .
\end{equation}

Correspondingly, the contribution of each term is given as follows,
\ba
\label{ct-kernel-C1}
\Delta \calP_{\gamma\, C_1}
&=&
{C_1\,\operatorname{Im}\!\left[{\kappa}\,
\int_{x}^{\infty_{\rm BD}} dy\,y
\left[H_{\frac{D-3}{2}}^{(2)}(y)\right]^2
\right]} \, ,
\ea
\ba
\label{ct-kernel-C2}
\Delta \calP_{\gamma\, C_2}
&=&
{C_2\,\operatorname{Im}\!\left[{\kappa}\,
\int_{x}^{\infty_{\rm BD}} dy\,y
\left[H_{\frac{D-1}{2}}^{(2)}(y)\right]^2
\right]} \, ,
\ea
and
\ba
\label{ct-kernel-C3}
\Delta \calP_{\gamma\, C_3}
&=&
{- C_3\,\operatorname{Im}\!\left[{\kappa}\,
\int_{x}^{\infty_{\rm BD}} dy\,y^3
\left(
  \left[H_{\frac{D-1}{2}}^{(2)}(y)\right]^2
  -
  \left[H_{\frac{D-3}{2}}^{(2)}(y)\right]^2
\right)\right]} \, ,
\ea
in which $y\equiv-k\tau$ is the integration variable and $x\equiv-k\tau_0$ is the observation variable, and 
\ba
\label{K-def}
\kappa &\equiv&{
\frac{2^{4-D}\mu^{-\delta}\pi^{(5-D)/2}D H^D x^{D-1}}
     {M_P^4\,\Gamma\!\left(\frac{D-3}{2}\right)}
\left[H_{\frac{D-1}{2}}^{(1)}(x)\right]^2} \, .
\ea

Fortunately, the above integrals can be calculated analytically. The trick is to use the ``antiderivative" method as follows. Let us consider the integral involving $C_2$, which is,
\ba
I_2\equiv \int_{x}^{{\infty_{\rm BD}}} dy \, y
\left[H_{\nu}^{(2)}(y)\right]^2 \, .
\ea
The goal is to find a function ${ F}$ such that $F'= y \left[H_{\nu}^{(2)}(y)\right]^2$. Using the form of the Bessel differential equation,
\ba
y^2 w'' + y w' + (y^2- \nu^2) w=0 \, ,
\ea
one can easily show that $F$ has the following form,
\ba
F= \frac{1}{2} ( y^2- \nu^2) w^2 + \frac{1}{2} y^2 w'^2
\ea
in which  $w= H^{(2)}_\nu(y)$ and primes denote derivatives with respect to $y$.
Correspondingly, the integral $I_2$ takes the value
\ba
I_2= F({\infty_{\rm BD}})- F(x)= -F(x) \, .
\ea
The Bunch--Davies contour tilts $y$ into the lower half-plane at the upper endpoint, where the $e^{-iy}$ asymptotic of $H_\nu^{(2)}(y)$ is damped. We therefore obtain
\ba
I_2 = -\Big[\frac{1}{2} ( x^2- \nu^2) [H^{(2)}_\nu(x)]^2 + \frac{1}{2} x^2 [{\partial_y H^{(2)}_\nu(y)\big|_{y=x}}]^2 \Big]  \, .
\ea
The other integrals can be calculated similarly. 

Setting  $D=4+\delta$, and expanding to first order in $\delta$, each contribution is obtained to be, 
\begin{align}
\lim_{x\to0}\Delta\mathcal P_{\gamma\,C_1}
&=\frac{-8 H^4 C_1}{\pi^2 M_P^4}
\left[1+\delta\left(\ln\frac H\mu+\frac{13}{4}
-\frac{\gamma_{\rm E}+\ln(4\pi)}{2}\right)+O(\delta^2)\right]
\label{counter-C1},\\
\lim_{x\to0}\Delta\mathcal P_{\gamma\,C_2}
&=\frac{-24 H^4 C_2}{\pi^2 M_P^4}
\left[1+\delta\left(\ln\frac H\mu+\frac{31}{12}
-\frac{\gamma_{\rm E}+\ln(4\pi)}{2}\right)+O(\delta^2)\right]
\label{counter-C2},\\
\lim_{x\to0}\Delta\mathcal P_{\gamma\,C_3}
&=\frac{24 H^4 C_3}{\pi^2 M_P^4}
\left[1+\delta\left(\ln\frac H\mu+\frac{43}{12}
-\frac{\gamma_{\rm E}+\ln(4\pi)}{2}\right)+O(\delta^2)\right]
\label{counter-C3}.
\end{align}
An immediate conclusion from the above results is that there is no secular growth of $\ln(x)=-N$ in the counterterm contributions. This is essential, since we already noticed that the dependence on $N$ was cancelled in the combination $\Delta\mathcal P_{\gamma\,{\bf H_3}}+ \Delta\mathcal P_{\gamma\, {\bf H_4}}$ as well.

%%%%%%%%%%%%%%%%%%%%%
\section{Renormalization}
\label{Ren}

We now combine the quartic and cubic corrections with the counterterm contributions at fixed renormalized $H$. The $J_1$ term in Eq.~\eqref{H3-two-moments}, with $J_1$ given by Eq.~\eqref{H3-first-moment}, cancels the quartic correction in Eq.~\eqref{H4-BD-power}. At leading order in the late-time expansion this cancellation already holds at fixed $D$, as shown in Eq.~\eqref{H3-bare-exact}. It removes the terms proportional to $L_D$, including the secular logarithm, as well as the finite term generated by the $O(\delta)$ part of $L_D$ multiplying the pole. Thus Eq.~\eqref{H3-bare-sum} already gives the sum of the two bare diagrams. In particular, the remaining pole is
\begin{equation}
 \left.\Delta\mathcal P_\gamma^{\rm bare}\right|_{\rm pole}
 =\frac{H^4}{\pi^4M_P^4}\frac{9-5\beta^2}{120\delta}.
 \label{ren-bare-two}
\end{equation}

%%%%%%%%%%%%%%%%%%%%%
\subsection{Pole subtraction and finite spectrum}

To implement the effects of counterterms to absorb the $\delta^{-1}$ divergence, let us  write $C_i=u_i/\delta+v_i+O(\delta)$, where $u_i$ and $v_i$ are the pole residue and finite part of each coefficient. The counterterms in Eqs.~\eqref{counter-C1}--\eqref{counter-C3} cancel Eq.~\eqref{ren-bare-two} provided that, 
\begin{equation}
 u_1+3u_2-3u_3=\frac{9-5\beta^2}{960\pi^2}.
 \label{ren-U}
\end{equation}
The late-time power spectrum only fixes this combination. In particular, this reduced tensor calculation does not determine the individual covariant curvature counterterms or renormalize the full correlator at arbitrary observation time. To give an explicit finite result, we assign the pole to the Einstein--Hilbert-like kinetic insertion in the reduced tensor basis of Eq.~\eqref{H-ct} and set the finite coefficients to zero at the subtraction scale. This amounts to,
\begin{equation}
 u_1=-u_2=-\frac{9-5\beta^2}{1920\pi^2},
 \qquad u_3=0,\qquad v_i=0 .
 \label{ren-finite-prescription}
\end{equation}

The terms of first order in $\delta$ in Eqs.~\eqref{counter-C1}--\eqref{counter-C3} contribute to the finite spectrum because they multiply $u_i/\delta$. In the prescription above their sum gives, 
\begin{equation}
 \Delta\mathcal P_{\gamma\,{\rm ct}}
 =-\frac{H^4}{\pi^4 M_P^4}\frac{9-5\beta^2}{120}
 \left[\frac1\delta+\ln\frac{H}{\mu}
             +\frac94-\frac{\gamma_{\rm E}+\ln(4\pi)}{2}\right]
 +O(\delta).
 \label{ren-pole-subtraction}
\end{equation}
Adding this to Eq.~\eqref{H3-bare-sum} removes the pole and leaves one power of $\ln(H/\mu)$. Defining $\bar\mu^2 \equiv4\pi e^{-\gamma_{\rm E}}\mu^2$, the renormalized one-loop correction is
\begin{equation}
 \boxed{\begin{aligned}
 \Delta\mathcal P_\gamma^{\rm ren}
 &=\frac{H^4}{\pi^4 M_P^4}\Bigg\{
 \frac{9-5\beta^2}{120}
 \left[K(n)+\ln\frac{H}{\bar\mu}-\frac{13}{12}\right]\\
 &\hspace{12mm}+\frac{\beta^2(\beta^2-2)n}{120}K'(n)
 -\frac{\beta^4}{120}+\frac{\beta^2}{40}+\frac{19}{400}
 \Bigg\}.
 \end{aligned}}
 \label{ren-final}
\end{equation}
Here $n=\sqrt{9/4-\beta^2}$ and $K(n)$ is the symmetric digamma combination used in Eq.~\eqref{H3-bare-sum}. Note that for imaginary $n$, $K(n)$ and $nK'(n)$ are real. An important conclusion is that the renormalized power spectrum is time-independent at late times and does not exhibit secular growth. The absence of secular growth is common to both the bare sum and the counterterms. The conservation of the tensor power spectrum on superhorizon scales at one loop was previously demonstrated for effectively massless scalar fluctuations in 
\cite{Ballesteros:2024qqx} and \cite{Braglia:2025cee}. Our analysis extends this result to a spectator field of arbitrary mass in dS background.

We comment that other choices of $u_i$ satisfying Eq.~\eqref{ren-U}, or nonzero finite coefficients $v_i$, add the following local shift to Eq.~\eqref{ren-final},
\begin{equation}
 -\frac{8H^4}{\pi^2 M_P^4}
 \left[u_1+u_2-4u_3+v_1+3v_2-3v_3\right].
 \label{ren-general-finite}
\end{equation}
Separate covariant couplings require additional matching conditions. The explicit dependence of Eq. (\ref{ren-final}) on the renormalization scale \(\bar\mu\) is compensated by the running of the renormalized gravitational couplings, so that the physical tensor power spectrum is independent of the arbitrary subtraction scale.

In the massless limit $\beta\to0$, Eq.~\eqref{ren-final} reduces to
\begin{equation}
\left.\Delta\mathcal{P}_{\gamma}^{\rm ren}\right|_{\beta=0}
=\frac{3H^4}{40\pi^4 M_P^4}
\left[
\ln\big(\frac{H}{\bar{\mu}}\big)
-\gamma_{\rm E}+\frac{7}{15}
\right].
\end{equation}
Comparing with the results of Ref.~\cite{Ballesteros:2024qqx}, 
 the coefficient of $\ln(H/\mu)$ agrees with Eq.~(87) of Ref.~\cite{Ballesteros:2024qqx}.  However, note that here we calculate the full power spectrum including both polarizations 
 while in \cite{Ballesteros:2024qqx} they look at a single polarization so our result is larger by a factor of 2.  The finite constant follows from Eq.~\eqref{ren-finite-prescription}.

%%%%%%%%%%%%%%
\subsection{Heavy Fields and Physical Implications}
\label{heavy}

In the heavy-mass limit, the leading term of $Q_D/H^D$ in Eq.~\eqref{H4-BD-qd-exact} is proportional to $\beta^D$ at fixed $D$. The leading part of the differential operator in Eq.~\eqref{H3-bare-exact} annihilates this term,
\begin{equation}
 \left[D-2\beta^2\frac{\partial}{\partial\beta^2}\right]\beta^D=0.
 \label{ren-cancel-heavy}
\end{equation}
The remaining contribution starts at order $\beta^{D-2}$. The same cancellation can be seen directly in Eq.~\eqref{ren-final}. At large $\beta$, we have $K(n)=\ln\beta+5/(6\beta^2)+O(\beta^{-4})$ and $nK'(n)=1-47/(12\beta^2)+O(\beta^{-4})$. The leading part of the $K'(n)$ term cancels the explicit $-\beta^4/120$. Using $\ln(H/\bar\mu)+\ln\beta=\ln(m/\bar\mu)$ then gives,
\begin{equation}
 \Delta\calP_{\gamma}^{\rm ren}
 =-\frac{m^2H^2}{48\pi^4M_P^4}
 \left[\ln\frac{m^2}{\bar\mu^2}-1\right]
 +{ O}\!\left(\frac{H^4}{M_P^4}\right),\qquad m\gg H .
 \label{finite2}
\end{equation} The remainder includes terms of order $H^4/M_P^4$ as well as a subleading scale logarithm. In particular it remains of order $H^4/M_P^4$ when $\bar\mu=m$.

The total power spectrum in the heavy mass limit, including the contribution of the tree level, is given by
\begin{equation}
 \calP_{\gamma\,{\rm total}}
 =\frac{2H^2}{\pi^2 M_P^2}
 -\frac{m^2H^2}{48\pi^4M_P^4}
  \left[\ln\frac{m^2}{\bar\mu^2}-1\right]
 +{ O}\!\left(\frac{H^4}{M_P^4}\right)
 \quad\text{(through one loop)} .
 \label{tot-power}
\end{equation}

In comparison, the quantum fluctuations of the spectator field contribute to the vacuum energy density at order $m^4$ \cite{Firouzjahi:2024tyt}. The distinction between this contribution and the direct correction to the tensor power spectrum can be understood from the one-loop effective action. Expanding the established curved-spacetime result of Eqs.~(3.13) and (3.17) of Ref.~\cite{Markkanen:2018bfx} for a minimally coupled real scalar in the limit $m^2\gg R$, we obtain in the $\overline{\rm MS}$ 
prescription the following effective action, 
\ba
 \Delta S_{\rm loc}=\int d^4x\sqrt{-g}
 \left[-\rho_v^{(0)}+\frac{\Delta M_P^2}{2}R
 +\text{ higher curvature terms}\right],
 \ea
 with
 \ba
 \label{ren-local-action}
 \rho_v^{(0)}\equiv\frac{m^4}{64\pi^2}
 \left[\ln\frac{m^2}{\bar\mu^2}-\frac32\right],
 \label{CC-tot}
 \ea
 and
 \ba
 \Delta M_P^2\equiv\frac{m^2}{96\pi^2}
 \left[\ln\frac{m^2}{\bar\mu^2}-1\right].
 \label{ren-local-threshold}
\ea
The finite cosmological constant coupling is a separate input.

To compare with our one-loop analysis, starting with the tree level tensor power spectrum,
\begin{equation}
 \calP_{\gamma\,{\rm tree}}=\frac{2H^2}{\pi^2M_P^2},
 \label{ren-local-tree}
\end{equation}
the shift in the Planck mass induces the following correction at fixed $H$,
\begin{align}
 \left.\Delta\calP_{\gamma\,{\rm tree}}\right|_H
 &=\frac{\partial\calP_{\gamma\,{\rm tree}}}{\partial M_P^2}
 \Delta M_P^2
 =-\frac{2H^2}{\pi^2M_P^4}\Delta M_P^2 \nonumber\\
 &=-\frac{m^2H^2}{48\pi^4M_P^4}
 \Big[\ln\frac{m^2}{\bar\mu^2}-1\Big].
 \label{ren-local-power}
\end{align}
This agrees with our Eq.~\eqref{finite2} obtained from direct in-in calculation, including the finite constant in the stated subtraction prescription.

%%%%%%%%%%%%%%%%%%%%%%%%%%%%%%%%%%%%%%
\section{Summary and Discussions}

In this work, we have calculated the one-loop corrections to the primordial tensor power spectrum induced by a massive spectator field during inflation. To simplify the analysis, we have approximated the inflationary background by an exact dS spacetime with a constant Hubble rate $H$. For regularization and renormalization, we employed the dimensional regularization scheme and obtained the mode functions in a $D$-dimensional dS spacetime. We used the perturbative in-in formalism to calculate the loop corrections.

The one-loop correction from the quartic Hamiltonian ${\bf H_4}$ was relatively straightforward to calculate, as it involves a single time integral. We have calculated the corresponding one-loop correction for arbitrary values of $\beta$. The quartic loop correction has a pole $\delta^{-1}$ with a coefficient proportional to $\beta^2 (\beta^2-2)$. Interestingly, this pole term vanishes in two distinct limits: the massless limit $\beta=0$ and the limit $\beta=\sqrt2$, in which the mode functions coincide with those of a massless conformally coupled scalar in four dimensions. In addition, the quartic loop correction shows secular growth at late times, growing linearly with the number of e-folds $N$ since horizon exit. For a very heavy field with $m \gg H$, the finite part of the quartic loop correction contains a term proportional to $(m^4/M_P^4)L_4\ln(m H/\mu^2)$. We have repeated the above steps for the cubic Hamiltonian ${\bf H_3}$ as well. However, the in-in integrals are quite challenging in this case since one has to perform a nested double time integral (corresponding to two vertices of ${\bf H_3}$). Having calculated the loop correction from the cubic Hamiltonian analytically, we have confirmed that it follows a pattern similar to that of the quartic loop correction, but there are distinct differences as well. In particular, the pole term does not vanish in the two special limits $\beta=0$ and $\beta=\sqrt2$. The cubic correction also contains secular terms and contributions of order $m^4/M_P^4$ for large mass, as in the quartic loop correction. An interesting outcome is that the secular growth cancels in the sum of the quartic and cubic loop corrections in $\Delta\mathcal P_\gamma^{\rm bare}$ in Eq.~\eqref{H3-bare-sum}. This cancellation holds at the regulated dimension $D$, before expanding in $\delta$ and before adding the counterterms. It is consistent with the invariance of the scalar determinant under a constant traceless spatial shear.

To renormalize the loop corrections, we have included the effects of counterterms. These are constructed from curvature invariants, including $m^2 R$, $R^2$, $R_{\mu \nu} R^{\mu \nu}$ and $R_{\mu\nu \alpha \beta} R^{\mu\nu \alpha \beta}$, with $\Box R$ a total derivative. We have checked that the coefficients $C_i$ of the reduced tensor counterterms can be chosen such that the divergent $1/\delta$ pole in the total one-loop correction is absorbed. Furthermore, the counterterm contributions show no secular growth. This is consistent with the observation that the leading late-time bare sum $\Delta\mathcal P_\gamma^{\rm bare}$ is independent of $N$. The important conclusion, therefore, is that the renormalized tensor power spectrum freezes as we approach the future boundary of dS. This extends the conservation of the superhorizon tensor spectrum found in Refs.~\cite{Ballesteros:2024qqx,Braglia:2025cee} for effectively massless scalar fluctuations to a spectator field of arbitrary mass, although the frozen amplitude receives a finite correction in the chosen subtraction prescription. In the massless limit, the coefficient of the logarithm in the renormalized spectrum agrees with that of Ref.~\cite{Ballesteros:2024qqx} after accounting for the polarization convention.

An interesting conclusion of our analysis is that the leading renormalized loop correction for a heavy field scales like $m^2 H^2$ (up to a logarithm and the common factor $M_P^{-4}$) instead of the naive expectation $m^4$. This is because the corresponding leading terms $(\beta^4)$ cancel in $\Delta\mathcal P_\gamma^{\rm bare}$, leaving a contribution at order $\beta^2$. An independent check of this result follows from the one-loop effective action in the heavy-mass limit. The term linear in $R$ in the effective action of the massive scalar field induces a shift $M_P^2\rightarrow M_P^2+\Delta M_P^2$, with $\Delta M_P^2$ given in Eq.~\eqref{ren-local-threshold}. At fixed renormalized $H$, the corresponding fractional shift in the tree-level tensor power spectrum is $-\Delta M_P^2/M_P^2$. As shown in Eq.~\eqref{ren-local-power}, this reproduces the leading heavy-mass result of our direct in-in calculation in Eq.~\eqref{finite2}, including both the coefficient of the logarithmic term and the finite constant in the stated subtraction prescription. This agreement provides an independent consistency check of the in-in analysis and identifies the leading $m^2H^2$ correction with the renormalization of the Einstein--Hilbert term. When Newton's constant is matched below the scalar mass threshold, this local correction is incorporated into the tree-level spectrum expressed in terms of the measured Planck mass. The vacuum energy contribution of order $m^4$, on the other hand, can still affect the tensor amplitude indirectly through a change in the background value of $H$. 

There are a number of directions in which the current analysis can be extended. An interesting question is to consider a scalar field with a nonminimal coupling $\xi R \chi^2$, including the conformal value $\xi=1/6$ in four dimensions. This coupling changes the scalar stress-tensor vertices and offers a test of the relation between the two scalar moments. Another question to investigate is the loop correction at an arbitrary observation time $\tau_0$. In the current analysis, we keep $\tau_0$ finite during the reduction of the nested time integrals and then extract the leading late-time term as $x=-k\tau_0\to0$. It is an interesting question whether the cancellation of the $m^4$ terms persists at finite observation time and how the tensor power spectrum approaches its frozen late-time value.

%%%%%%%%%%%%%%%%%%%%%%%%%

\vspace{0.7cm}

{\bf Acknowledgments:}  We thank  Sadra Jazayeri, Matteo Braglia, Lucas Pinol, Guillermo Ballesteros, Jesus Gambin Egea, and Flavio Riccardi  for insightful discussions and correspondences. 
This work is partially supported by the INSF  of Iran under the grant  number 4045105. \\

\vspace{0.5cm}
{\bf Use of artificial intelligence:}   
ChatGPT (GPT-6) was used in assisting with the mathematical analysis and manuscript editing.  The research questions and underlying theoretical framework were developed by the authors. 
All AI-assisted results were independently verified and critically examined by the authors, who take full responsibility for this work.

%%%%%%%%%%%%%%%%%%%

%%%%%%%%%%%%%%%%%%%%%%%%%%%%%%%%%%%%%%
\appendix
\section{Evaluation of the quartic  in-in time  integral}
\label{app:quartic-time}

Our goal here is to calculate the  kernel $ \mathcal T_D(x)$ in Eq.~\eqref{H4-BD-time-kernel} at finite $x=-k\tau_0$ exactly.  

Set $y\equiv-k\tau$, $d=D-1$  and $\nu=d/2$. Also, let us write the  tensor mode of Eq.~\eqref{gamma-k} as follows, 
\begin{equation}
 \gamma_k(\tau)=C_k e^{i\phi_\nu}y^\nu g(y),\qquad
 C_k^2=\frac{\pi}{H M_P^2}\left(\frac Hk\right)^d,\qquad
 g(y)=H^{(1)}_\nu(y),\qquad
 \phi_\nu=\frac\pi2\Big(\nu+\frac12\Big).
 \label{H4-BD-direct-mode}
\end{equation}
The scale factor is $k/(Hy)$. The power $y^{2\nu}=y^d$ in the squared mode cancels all but one inverse power of $y$ in $a^{d+1}$. Reversing the integration limits to absorb $d\tau=-dy/k$, we obtain
\begin{align}
 \int_{-\infty_{\rm BD}}^{\tau_0}d\tau\,a^{d+1}\gamma_k(\tau)^2
 &=\frac{C_k^2}{k}\left(\frac{k}{H}\right)^{d+1}
     e^{2i\phi_\nu}\int_x^{\infty_{\rm BD}}\frac{dy}{y}\,g(y)^2
 \nonumber\\
 &=\frac{\pi e^{2i\phi_\nu}}{M_P^2H^2}\,\mathcal I_\nu(x).
 \label{H4-BD-direct-scaling}
\end{align}
 where, 
\begin{equation}
 \mathcal I_\nu(x)\equiv \int_x^{\infty_{\rm BD}}\frac{dy}{y}\,g(y)^2,
 \label{H4-BD-direct-I}
\end{equation}
and from there, our desired kernel is expressed as
\ba
\label{TauD-eq2}
\mathcal T_D(x)=\frac{\pi C_k^2x^d}{M_P^2H^2}
       \operatorname{Im}\!\big[g^*(x)^2\,\mathcal I_\nu(x)\big].
\ea
The phase $e^{2i\phi_\nu}$ cancels against the phase of the external modes. The past endpoint in the $y$ plane is tilted into the upper half-plane so that the positive-frequency factor $e^{iy}$ is damped.

To evaluate $\mathcal I_\nu(x)$, define $h(y)\equiv \partial_\nu H_\nu^{(1)}(y)$, with the argument held fixed. Here the order derivative is a mathematical device for finding a primitive of $g^2/y$. The Bessel equation for $g(y)$ is given by, 
\ba
 (y g')'+\Big(y-\frac{\nu^2}{y}\Big)g=0 \, .
 \label{H4-BD-direct-bessel}
 \ea
 where primes denote  derivatives with respect to $y$.
 Taking the derivative of the above equation with respect to $\nu$ yields, 
 \ba
 (y h')'+\Big(y-\frac{\nu^2}{y}\Big)h=\frac{2\nu}{y}g .
 \label{H4-BD-direct-order}
\ea
 Multiplying Eq.~\eqref{H4-BD-direct-order} by $g$ and subtracting Eq.~\eqref{H4-BD-direct-bessel} multiplied by $h$ gives
\begin{equation}
 \frac{d}{dy}\left[y(gh'-g'h)\right]
 =g(yh')'-h(yg')'=\frac{2\nu}{y}g^2 .
 \label{H4-BD-direct-primitive}
\end{equation}
This provides a direct way to calculate $\mathcal I_\nu(x)$ in 
Eq. (\ref{H4-BD-direct-I}). 
Both $g$ and $h$ have the same decaying exponential at the Bunch--Davies endpoint. The upper boundary term in Eq.~\eqref{H4-BD-direct-primitive} vanishes, leaving
\begin{equation}
 \mathcal I_\nu(x)=-\frac{x}{2\nu}\big[gh'-g'h\big]_x.
 \label{H4-BD-direct-boundary}
\end{equation}

Our next task is to calculate the imaginary part in Eq.~\eqref{TauD-eq2}. For this purpose, let us consider the Wronskian of the Hankel function.   For real $\nu$ near $3/2$ and real positive $x$, the Hankel Wronskian is
\begin{equation}
 g^* g'-g^{*\prime} g=\frac{4i}{\pi x}.
 \label{H4-BD-direct-wronskian}
\end{equation}
 Since the Wronskian is independent of $\nu$, its order derivative gives $A-A^*=0$, where $A \equiv g^*h'-g^{*\prime}h$ at $x$. The product needed in Eq.~\eqref{TauD-eq2} is therefore
\begin{equation}
 (g^*)^2(gh'-g'h)
 = |g|^2 A-g^*h\,(g^*g'-g^{*\prime}g)
 = |g|^2 A-\frac{4i}{\pi x} g^*h .
 \label{H4-BD-direct-product}
\end{equation}
The first term is real. Combining the second term with Eq.~\eqref{H4-BD-direct-boundary} yields
\begin{equation}
 \operatorname{Im}\!\big[g^*(x)^2\,\mathcal I_\nu(x)\big]
 =\frac{2}{\pi\nu}\operatorname{Re}(g^*h)
 =\frac{1}{\pi\nu}\partial_\nu|H_\nu^{(1)}(x)|^2 .
 \label{H4-BD-direct-hankel}
\end{equation}
Thus the exact finite $x$ time kernel  $\mathcal T_D(x)$ is
\begin{equation}
 \mathcal T_D(x)=\frac{C_k^2x^{D-1}}{\nu M_P^2H^2}
                    \partial_\nu|H_\nu^{(1)}(x)|^2 .
 \label{app-H4-exact}
\end{equation}
The derivative in Eq.~\eqref{app-H4-exact} acts only on the Hankel index. The factors $C_k^2$ and $x^{D-1}$ are those of the original external tensor modes.

%%%%%%%%%%%%%%%%%%%%%%%%%%%%%%%%%%%
\section{Direct in-in evaluation of the cubic correction}
\label{app:cubic-inin}
\begingroup
%\color{blue}
\hypersetup{linkcolor=blue,citecolor=black,urlcolor=black}

%The quartic diagram gives a term proportional to $L_D$, which grows with the number of e-folds after horizon exit. To decide whether this growth survives in the spectrum, we need the coefficient of the same term in the cubic diagram. The difficulty in Eq.~\eqref{loop-cubic2} is that the two scalar lines couple the two integration times, even for an external mode well outside the horizon.

%We first show how the tensor wave equation removes one time integration at finite $x=-k\tau_0$. This will allow us to identify the origin of the logarithm and to calculate its coefficient in terms of the same scalar integral $Q_D$ as in the quartic diagram. Throughout, $k>0$.

Our starting point is the nested integral in Eq.~\eqref{loop-cubic2}. In contrast to the quartic diagram, the scalar modes at the two vertices depend on both loop momenta $p$ and $q=|\bfk-\bfp|$, and the two time integrations are not separable. We want to reduce the number of time integrations before taking the late-time limit. 
%In particular, setting $k=0$ at the outset would not justify the limit $x=-k\tau_0\to0$ at fixed $k$.

The strategy is to recognize the two external tensor lines as Green functions of the same wave operator. If the scalar loop kernel obeys an identity allowing this operator to be transferred from one vertex to the other, the two tensor Green functions can be replaced by an order derivative of a single Green function. We will establish this identity, including the contour boundary terms. 
%rather than assume it. 
We then examine the late-time limit of the resulting single time integral. Finally, we calculate the two scalar moments $J_1$ and $J_2$ of Sec.~\ref{sec:cubic-inin-eval} and recover the pole and finite part of the bare sum.

\subsection{The two vertices on the in-in contour}

We want to remove one of the two vertex integrations in Eq.~\eqref{loop-cubic2}. In the ordered form, the boundary at coincident vertex times must be tracked when a time derivative acts on the integrand. On the closed in-in contour, the jump of the tensor Green function accounts for this boundary. Acting on either tensor line with the wave operator then produces a contour delta function and collapses one integration. The reduction in the next subsection relates the two choices by transferring the wave operator between the two time arguments of the scalar loop kernel. To set up that step we first recover the contour representation of the ordered integral.

Let $t=-\tau$, $t_0=-\tau_0$, $d=D-1$ and $\nu=d/2$. Removing $t^\nu$ from the tensor mode leaves the Bessel operator, symmetric with measure $dt/t$. We display its order separately since we shall need to vary the two tensor orders independently at fixed scalar mass,
\begin{equation}
 v_\alpha(t)=\frac{\sqrt\pi}{2}e^{i\pi(\alpha+1/2)/2}H^{(1)}_\alpha(kt),
 \qquad D_k v_\alpha=\alpha^2v_\alpha,\qquad D_k \equiv(t\partial_t)^2+k^2t^2 .
\end{equation}
The physical value is $\alpha=\nu$. To isolate the scalar pair at each vertex, notice that the extra weight $p^4(1-u^2)^2$ from the polarization contraction raises both powers in the momentum measure to those in $2h=d+4$ spatial dimensions. Indeed, using $V_{d+2}/V_{d-2}=4\pi^2/[(d-1)(d+1)]$ gives
\begin{equation}
 \frac{V_{d-2}}{(2\pi)^d(d-1)(d+1)}
 \int_0^\infty dp\,p^{d+3}\int_{-1}^1du\,(1-u^2)^{(d+1)/2}(\cdots)
 =4\pi^2\int\frac{d^{2h}p}{(2\pi)^{2h}}(\cdots).
 \label{B-measure}
\end{equation}
Only the measure changes. With $f$ given by Eq.~\eqref{cubic-modes}, we have $a^{d-1}\chi_p\chi_q=(\pi/4)t f(pt)f(qt)$. Absorbing the extra power of $t$ needed for $dt/t$, Eq.~\eqref{X-def} becomes
\begin{equation}
 dt\,X(-t)=\frac{4H^{d-1}t_0^\nu}{M_P^2}\frac{dt}{t}
 v_\nu(t)v_\nu^*(t_0) F_{pq}(t),\qquad
 F_{pq}(t) \equiv \frac{\pi}{4}t^h f(pt)f(qt).
 \label{B-vertex}
\end{equation}
The product of scalar pairs integrated over the loop momentum is thus
\begin{equation}
 C_k(t_1,t_2) \equiv \int\frac{d^{2h}p}{(2\pi)^{2h}}
 F_{pq}(t_1)F_{pq}^*(t_2).
 \label{B-pair}
\end{equation}
The vertex factor in Eq.~\eqref{B-vertex} shows which tensor mode products must appear on the contour. Each tensor in the equal-time correlator is contracted with the tensor field at a different vertex. The resulting two tensor lines therefore run from the observation point to the respective vertices. The scalar contraction in Eq.~\eqref{B-pair} runs between the vertices. To sum the forward and return assignments, we use $\theta_C(1,2)=1$ when point 1 is later than point 2 on the contour and zero otherwise. For complex times the star denotes continuation from the conjugate mode on the real axis. The ordered kernels are
\begin{align}
 \mathcal C_k(1,2)& \equiv i\big[\theta_C(1,2)C_k(t_1,t_2)
                 +\theta_C(2,1)C_k(t_2,t_1)\big],\\
 G_\alpha(1,2)& \equiv i\big[\theta_C(1,2)v_\alpha(t_1)v_\alpha^*(t_2)
               +\theta_C(2,1)v_\alpha(t_2)v_\alpha^*(t_1)\big].
 \label{B-contour}
\end{align}
To assemble the cubic diagram, use $G_\nu$ once for each external tensor contraction, and integrate the shared vertex arguments of the three kernels over the contour $C$,
\begin{equation}
 \bigl(G_\nu\mathcal C_kG_\nu\bigr)(t_0,t_0)
  \equiv \int_C\frac{d\tau_1}{-\tau_1}
       \int_C\frac{d\tau_2}{-\tau_2}\,
 G_\nu(0,1)\,\mathcal C_k(1,2)\,G_\nu(2,0).
 \label{B-contour-convolution}
\end{equation}
Here $0$ denotes the observation point at the contour turn, and $1,2$ denote the vertices, each with a time and a branch assignment. The first and last factors are the two instances of the same Green function. The middle factor already includes the loop momentum integral. For each vertex the measure $d\tau/(-\tau)=-dt/t$ gives $+\int_{t_0}^\infty dt/t$ on the forward branch and the opposite sign on the return branch, with the respective BD prescriptions.

To compare Eq.~\eqref{B-contour-convolution} with the ordered form and fix the relative normalization, write $g_i \equiv v_\nu(t_i)v_\nu^*(t_0)$. After extracting the factors in Eqs.~\eqref{B-measure} and \eqref{B-vertex}, the integral in Eq.~\eqref{loop-cubic2} is
\begin{equation}
 I_{\rm ord}=\int_{t_0}^\infty\frac{dt_1}{t_1}
 \int_{t_1}^\infty\frac{dt_2}{t_2}\,
 2\operatorname{Im}g_1\,\operatorname{Im}\big[g_2^* C_k(t_1,t_2)\big].
 \label{B-ord}
\end{equation}
For example, when both vertices lie on the forward branch, $0$ is later than both on the contour. Equation~\eqref{B-contour} then gives $G_\nu(0,1)=i g_1^*$ and $G_\nu(2,0)=i g_2^*$. On the triangle $t_1<t_2$ one also has $\mathcal C_k(1,2)=iC_k(t_1,t_2)$. In the convolution divided by $i$, these three factors of $i$ give a minus sign. Including both branches and folding both time orderings onto $t_1<t_2$, the same and opposite branch terms give, respectively,
\begin{equation}
 -4\operatorname{Re}[g_1^*g_2^* C_k(t_1,t_2)]
 +4\operatorname{Re}[g_1g_2^* C_k(t_1,t_2)]
 =-8\operatorname{Im}g_1\,\operatorname{Im}[g_2^* C_k(t_1,t_2)] .
\end{equation}
Comparing with Eq.~\eqref{B-ord}, we obtain
\begin{equation}
I_{\rm ord}=-\frac{1}{4i}
 (G_\nu\mathcal C_kG_\nu)(t_0,t_0).
 \label{B-four}
\end{equation}

\subsection{Reduction to one time integral}

Either tensor line in Eq.~\eqref{B-four} can supply the delta function. To relate the two choices we must be able to move $D_k$ from one argument of $\mathcal C_k$ to the other. At fixed loop momentum the two actions differ. We show that their difference integrates to zero by writing $D_k$ as a symmetric operator in the scalar momenta.

For this purpose change variables from $p,u$ to $p,q$. Since $|du|=q\,dq/(pk)$, the measure on $|p-q|\le k\le p+q$ is proportional to $w\,dp\,dq$, where
\begin{equation}
 \Delta=4p^2k^2(1-u^2)=4p^2q^2-(p^2+q^2-k^2)^2,\qquad
 w=pq\,\Delta^{(2h-3)/2}.
\end{equation}
The time derivatives can now be exchanged for momentum derivatives. The explicit power $t^h$ and the two scalar mode equations give
\begin{align}
\label{B12}
 t\partial_t F_{pq}&=(h+p\partial_p+q\partial_q)F_{pq},\\
 \label{B13}
 t^2F_{pq}&=-\left(\partial_p^2+p^{-1}\partial_p-n_D^2/p^2\right)F_{pq}
 =-\left(\partial_q^2+q^{-1}\partial_q-n_D^2/q^2\right)F_{pq}.
\end{align}

We now need to transfer the momentum derivatives from one scalar factor to the other inside the loop integral. Since the momentum measure is \(w\,dp\,dq\), we seek a form in which the weighted difference of the two actions is a total divergence. This requires checking that the first-derivative coefficients obtained from 
Eqs. (\ref{B12}) and (\ref{B13}) are precisely \(w^{-1}\partial_i(wA^{ij})\), with \(A^{ij}\) given by the second-derivative coefficients. The symmetry of \(A^{ij}\) then reduces the difference of the two actions to a boundary flux.

To treat the two momenta symmetrically, split $k^2=a+b$ with $a=(k^2+p^2-q^2)/2$ and $b=(k^2+q^2-p^2)/2$. Use the $p$ equation on $at^2$ and the $q$ equation on $bt^2$. Then the diagonal second derivative coefficients coincide, $p^2-a=q^2-b$, and collecting derivatives gives
\begin{align}
 A&=\begin{pmatrix}p^2-a&pq\\pq&q^2-b\end{pmatrix},
 \qquad A\nabla\Delta=2\Delta\binom{p}{q},\\
 D_k F_{pq}
 &=\left[\frac1w\partial_i(wA^{ij}\partial_j)
       +h^2+n_D^2\left(\frac a{p^2}+\frac b{q^2}\right)\right]F_{pq}.
 \label{B-div}
\end{align}
Here $i,j$ run over $p,q$. For example, using the displayed identity for $\nabla\Delta$ gives $w^{-1}\partial_i(wA^{ip})=(2h+1)p-a/p$, precisely the coefficient from the mode equations.

We can now see what survives when the operator acts on the two vertices in turn. Writing $F_i=F_{pq}(t_i)$, the multiplication terms cancel and
\begin{equation}
 w[(D_{k,1}F_1)F_2^*-F_1(D_{k,2}F_2^*)]
 =\partial_i\!\left[wA^{ij}(F_2^*\partial_jF_1-F_1\partial_jF_2^*)\right].
\end{equation}

Discarding the total derivative terms with appropriate boundary properties, we finally obtain 
\begin{equation}
 (D_{k,1}-D_{k,2})\mathcal C_k(1,2)=0 .
 \label{B-contact}
\end{equation}

For the tensor line itself the first derivative jumps. With our contour orientation the Wronskian gives
\begin{equation}
 v_\alpha^*t\partial_t v_\alpha-v_\alpha t\partial_t v_\alpha^*=i,
 \qquad (D_k-\alpha^2)G_\alpha=\mathbf 1_C ,
 \label{B-jump}
\end{equation}
where $\mathbf 1_C$ is the identity for the contour measure.

If both tensor orders are equal, their eigenvalue terms cancel when we transfer $D_k$. To retain the double integral, take distinct orders $\alpha,\eta$ on the left and right of Eq.~\eqref{B-contact}. Integrating by parts, the two branches cancel at the turn (which may be placed just beyond observation), and the BD tilts suppress the past endpoints for $k>0$. Equation~\eqref{B-jump} then gives
\begin{align}
 0&=(\mathbf 1_C+\alpha^2G_\alpha)\mathcal C_kG_\eta
       -G_\alpha\mathcal C_k(\mathbf 1_C+\eta^2G_\eta),\\
 (\alpha^2-\eta^2)G_\alpha\mathcal C_kG_\eta
 &=G_\alpha\mathcal C_k-\mathcal C_kG_\eta .
\end{align}
At equal external times symmetry allows us to reverse the last product. Dividing first and then taking $\eta\to\alpha$ yields
\begin{align}
 (G_\alpha\mathcal C_kG_\alpha)(t_0,t_0)
 &=\lim_{\eta\to\alpha}\frac{(G_\alpha\mathcal C_k)(t_0,t_0)-(G_\eta\mathcal C_k)(t_0,t_0)}{\alpha^2-\eta^2}\nonumber\\
 &=\frac{1}{2\alpha}\partial_\alpha(G_\alpha\mathcal C_k)(t_0,t_0).
 \label{H3-time-transfer}
\end{align}
Only the tensor modes are differentiated. Summing the two branches in the remaining integral gives
\begin{equation}
 \frac{(G_\alpha\mathcal C_k)(t_0,t_0)}{i}
 =2\operatorname{Im}\left[
 v_\alpha^*(t_0)\int_{t_0}^{\infty_{\rm BD}}\frac{dt}{t}
 v_\alpha(t)C_k(t,t_0)\right].
 \label{B-single}
\end{equation}
The positive-frequency product here is damped in the upper half of the $t$ plane.

In summary, combining Eqs. (\ref{B-single}) and (\ref{H3-time-transfer}) we can calculated the nested integral Eq. (\ref{B-four}). 

%%%%%%%%%%%%%%%%%%%%%%%%%%%%%%%%
\subsection{The late-time limit and the origin of the two moments}

We can now take $x=kt_0\to0$. An expansion at fixed $p$ would miss momenta of order $1/t_0$. To retain this region set $\mathbf z=t_0\bfp$, $r=t/t_0$, so $qt_0=|\mathbf z-t_0\bfk|$. The powers of $t_0$ in the scalar pairs cancel those in the measure. Dividing out the growing tensor norm gives the exact expression
\begin{equation}
 \begin{aligned}
 &\frac{(G_\alpha\mathcal C_k)(t_0,t_0)}{i|v_\alpha(t_0)|^2}
 =\frac{\pi^2}{8}\operatorname{Im}
 \int_1^{\infty_{\rm BD}}dr\,r^{h-1}\frac{v_\alpha(rt_0)}{v_\alpha(t_0)}
 \\
 &\hspace{17mm}\times\int\frac{d^{2h}z}{(2\pi)^{2h}}\,
 f(zr)f(qt_0r)f^*(z)f^*(qt_0).
 \end{aligned}
 \label{B-scale}
\end{equation}
At fixed $r,z$ we have $qt_0\to z$ and, for positive $\alpha$,
\begin{equation}
 \frac{v_\alpha(rt_0)}{v_\alpha(t_0)}\to r^{-\alpha},\qquad
 |v_\alpha(t_0)|^2\simeq\frac{2^{2\alpha}\Gamma(\alpha)^2}{4\pi}x^{-2\alpha},
 \qquad
 \left.\partial_\alpha\ln|v_\alpha(t_0)|^2\right|_{\nu}=2L_D+O(1).
 \label{H3-response}
\end{equation}

To compare directly with the integrals of Sec.~\ref{sec:cubic-inin-eval}, set $y=zr$ and denote the leading value of the normalized integral by $\mathcal R_d(\alpha)$. Angular integration gives
\begin{equation}
 \mathcal R_d(\alpha)=c_d\int_0^\infty dz\,z^{h+\alpha-1}
 \operatorname{Im}\left[
 f^*(z)^2\int_z^{\infty_{\rm BD}}dy\,y^{h-\alpha-1} f(y)^2\right],
 \qquad c_d \equiv \frac{\pi^2 V_{d+3}}{8(2\pi)^{d+4}} .
 \label{B-mode-resolvent}
\end{equation}
At $\alpha=\nu$ the powers of $z,y$ are $d+1,1$. Differentiating them supplies $-\ln(y/z)$. Hence $\mathcal R_d(\nu)=J_1$ and $\mathcal R_d'(\nu)=-dJ_2$ where $J_1$ and $J_2$ are defined as follows, 
 \begin{equation}
 J_1 \equiv c_d
 \int_0^\infty dz\,z^D
 \operatorname{Im}
 \left[f^*(z)^2\int_z^{\infty_{\rm BD}}dy\,y f(y)^2\right] 
 \, ,
 \label{J1-def}
\end{equation}
and 
\begin{equation}
\label{J2-def}
 J_2 \equiv\frac{c_d}{d}
 \int_0^\infty dz\,z^D
 \operatorname{Im}\left[f^*(z)^2\int_z^{\infty_{\rm BD}}dy\,y f(y)^2
 \ln\frac{y}{z}\right] \, .
\end{equation}

Applying the product rule to $|v_\alpha(t_0)|^2\mathcal R_d(\alpha)$ in Eq.~\eqref{H3-time-transfer} gives
\begin{equation}
 \frac{(G_\nu\mathcal C_kG_\nu)(t_0,t_0)}{i|v_\nu(t_0)|^2}
 =\frac{2L_D}{d}J_1-J_2+O(1).
 \label{B-frozen}
\end{equation}
Thus all the leading time dependence comes from differentiating the external norm.

For comparison with the quartic diagram we restore the polarization sum. The factors from Eqs.~\eqref{loop-cubic2}, \eqref{B-measure} and \eqref{B-four} give $(-4)(4\pi^2)(-1/4)=4\pi^2$. Including both vertices, the coefficient multiplying Eq.~\eqref{B-frozen} tends to
\begin{equation}
 4\pi^2\mu^{-2\delta}\frac{16H^{2d-2}}{M_P^4}
 \frac{N_D V_{d-1}}{(2\pi)^d}x^d|v_\nu(t_0)|^2
 \ \longrightarrow\
 \frac{16\pi^2 H^4}{M_P^4}\left(\frac H\mu\right)^{2\delta}
 \frac{D(D-3)\Gamma(\nu)}{\pi^{(D+1)/2}} .
\end{equation}
This establishes Eq.~\eqref{H3-two-moments}.

\subsection{Evaluation of the scalar moments}

The radial weight $z^{D}$ in both moments $J_i$ is precisely that of $Q_D$ in Eq.~\eqref{H4-BD-radial}. We therefore seek to reduce the four scalar modes to the single norm
\begin{equation}
 U(z) \equiv |f(z)|^2=H_{n_D}^{(1)}(z)H_{n_D}^{(2)}(z).
 \label{B-mode}
\end{equation}
This analytic product includes the BD normalization for imaginary order. Imaginary parts below are continued as differences of the two BD boundary values divided by $2i$.

%For the radial integrations by parts one can work at $-2<d<-1$ with imaginary $n_D$. Indeed, Eq.~\eqref{B-mode-resolvent} converges there for $h\pm\alpha>0$ (the large-$z$ tail is $O(z^d)$). Thus we may continue this scalar integral from positive $\alpha$ to $\nu=h-2$ in that strip. The growing tensor limit above was taken at positive order. We impose $n_D^2=d^2/4-\beta^2$ after continuing the moment identities.

For $J_1$ the inner weight is $yf^2$. As in the counterterm calculation, multiplying the Bessel equation by $y\partial_y f$ allows us to integrate this weight exactly. Writing $\mathcal D=y\partial_y$ locally, we have
\begin{align}
 \mathcal D^2 f+(y^2-n_D^2)f&=0,\qquad
 \operatorname{Im}(f^*\mathcal D f)=\frac2\pi,\\
 \mathcal B(y)&=\tfrac12\big[(\mathcal D f)^2+(y^2-n_D^2)f^2\big],
 \qquad \partial_y\mathcal B=y f^2 .
 \label{B-primitive}
\end{align}
The primitive vanishes at the BD endpoint. At $y=z$ only its derivative term contributes to the imaginary part. By the Wronskian,
\begin{equation}
 \operatorname{Im}\left[f^{*2}(z)\int_z^{\infty_{\rm BD}}dy\,yf^2\right]
 =-\tfrac12\operatorname{Im}[(f^*\mathcal D f)^2]
 =-\frac{\mathcal D U}{\pi}.
\end{equation}
Since $z^{d+2}U$ vanishes at both ends in the strip, integrating by parts and using $V_{d+3}/V_{d-1}=4\pi^2/[d(d+2)]$ gives
\begin{equation}
 J_1=-\frac{c_d}{\pi}\int_0^\infty dz\,z^{d+1}\mathcal D U
 =\frac{(d+2)c_d}{\pi}\int_0^\infty dz\,z^{d+1}U
 =\frac{Q_D}{8\pi^2H^D}.
 \label{B-J1-result}
\end{equation}

For $J_2$ we use the same primitive to differentiate the logarithm. The lower boundary now vanishes since $\ln(y/z)=0$ there. Using the mode equation to write $\mathcal B=\tfrac14\mathcal D^2(f^2)+(y^2-n_D^2)f^2$, we find
\begin{align}
 \int_z^{\infty_{\rm BD}}dy\,yf^2\ln\frac yz
 &=-\int_z^{\infty_{\rm BD}}\frac{dy}{y}\mathcal B(y)\nonumber\\
 &=\tfrac14\mathcal D_z(f^2)-\int_z^{\infty_{\rm BD}}dy\,yf^2
 +n_D^2\int_z^{\infty_{\rm BD}}\frac{dy}{y}f^2 .
 \label{B-log-primitive}
\end{align}
The last integral has exactly the weight encountered in Appendix~\ref{app:quartic-time}. Differentiating the scalar equation with respect to $n_D$ produces the source $2n_D f$, so the same Wronskian argument as in Eq.~\eqref{H4-BD-direct-hankel} gives
\begin{equation}
 \operatorname{Im}\left[f^*(z)^2\int_z^{\infty_{\rm BD}}\frac{dy}{y}f(y)^2\right]
 =\frac{\partial_{n_D}U(z)}{\pi n_D}.
\end{equation}
The derivative now acts on the scalar order. The phase cancels for real order and Eq.~\eqref{B-mode} continues the result to imaginary order, with the quotient at zero understood by continuity.

Multiplying Eq.~\eqref{B-log-primitive} by $f^{*2}(z)$ and taking the imaginary part gives, in order, $U/\pi$, $\mathcal D U/\pi$ and $n_D\partial_{n_D}U/\pi$. Thus
\begin{align}
 J_2&=\frac{c_d}{\pi d}\int_0^\infty dz\,z^{d+1}
 (U+\mathcal D U+n_D\partial_{n_D}U)\nonumber\\
 &=-\frac{d+1-n_D\partial_{n_D}}{d(d+2)}J_1
 =-\frac{D+2n_D^2\partial_{\beta^2}}{(D-1)(D+1)}J_1 .
\end{align}
Here we integrated by parts as for $J_1$ and varied the mass at fixed $D,H$. This proves Eq.~\eqref{H3-moment-identity}.

\subsection{Cancellation and dimensional expansion}

We can now compare the coefficients of $L_D$ directly. Substituting Eq.~\eqref{B-J1-result} into Eq.~\eqref{H3-two-moments} and comparing with Eq.~\eqref{H4-BD-power} gives
\begin{equation}
 \left.\Delta\mathcal P_{\gamma H_3}\right|_{J_1}
 =\frac{4H^4}{M_P^4}\left(\frac H\mu\right)^{2\delta}
 \frac{D(D-3)\Gamma((D-1)/2)}{(D-1)\pi^{(D+1)/2}}
 \frac{Q_D}{H^D}L_D=-\Delta\mathcal P_{\gamma H_4}.
\end{equation}
This equality removes the entire leading quartic contribution at fixed $D$, including the constant in $L_D$. Only $-J_2$ times the cubic normalization survives, giving Eq.~\eqref{H3-bare-exact}.

To extract the finite amplitude we can reuse the quartic expansion. Comparing the prefactors, the bare sum follows by applying $-[D+2n_D^2\partial_{\beta^2}]/[2(D+1)]$ to the coefficient of $L_D$ before expanding $L_D$. In units of $H^4(H/\mu)^{2\delta}/(12\pi^4M_P^4)$ this coefficient is, by Eq.~\eqref{H4-BD-finite} and the digamma recurrence in Sec.~\ref{sec:cubic-inin-eval},
\begin{equation}
 \beta^2(\beta^2-2)\left[\frac1\delta+K(n)+\frac76-\ln(4\pi)\right]
 +3-3\beta^2+O(\delta).
 \label{B-J1-laurent}
\end{equation}
The pole requires the operator through first order in $\delta$. At fixed $\beta$, $n_D^2=n^2+3\delta/2+O(\delta^2)$, so
\begin{align}
 \frac{D+2n_D^2\partial_{\beta^2}}{D+1}
 &=\frac{4+2n^2\partial_{\beta^2}}{5}
 +\frac{\delta}{5}
   \left[1+3\partial_{\beta^2}
      -\frac{4+2n^2\partial_{\beta^2}}{5}\right]+O(\delta^2),\\
 (4+2n^2\partial_{\beta^2})[\beta^2(\beta^2-2)]&=5\beta^2-9 .
 \label{B-op-expansion}
\end{align}
The second line fixes the residue. For the finite part, $2n^2\partial_{\beta^2}K=-nK'(n)$. The operator $4+2n^2\partial_{\beta^2}$ acting on $3-3\beta^2$ gives $-6\beta^2-3/2$, while the first-order correction inside the square bracket acts on the pole polynomial to give $\beta^4+3\beta^2-21/5$. Including the scale logarithm from $(H/\mu)^{2\delta}$, we obtain
\begin{align}
 \Delta\mathcal P_{\gamma H_3}
 &=-\Delta\mathcal P_{\gamma H_4}
 +\frac{H^4}{\pi^4 M_P^4}\Bigg\{
 \frac{9-5\beta^2}{120}\left[\frac1\delta+K(n)+\ln\frac{H^2}{4\pi\mu^2}+\frac76\right]\nonumber\\
 &\qquad+\frac{\beta^2(\beta^2-2)n}{120}K'(n)-\frac{\beta^4}{120}+\frac{\beta^2}{40}+\frac{19}{400}\Bigg\}+O(\delta).
 \label{H3-BD-finite}
\end{align}
Adding the quartic diagram gives Eq.~\eqref{H3-bare-sum}. The remaining pole is independent of the observation time and is subtracted in Sec.~\ref{Ren}.

%\par
%\endgroup

%%%%%%%%%%%%%%%%%%%%%%%%%%%%%%%%%%%

\begingroup
\hypersetup{urlcolor=red}


\begin{thebibliography}{99}
\bibitem{Planck:2018jri}
Planck collaboration, Y. Akrami et al., Planck 2018 results. X. Constraints on inflation, Astron. Astrophys. 641 (2020) A10, [\href{https://arxiv.org/abs/1807.06211}{1807.06211}].

\bibitem{orig46}
BICEP, Keck collaboration, P. A. R. Ade et al., BICEP/Keck XIII: Improved Constraints on Primordial Gravitational Waves using Planck, WMAP, and BICEP/Keck Observations through the 2018 Observing Season, Phys. Rev. Lett. 127 (2021) 151301, [\href{https://arxiv.org/abs/2110.00483}{2110.00483}].

\bibitem{Kodama:1984ziu}
H. Kodama and M. Sasaki, Cosmological perturbation theory, Prog. Theor. Phys. Suppl. 78 (1984) 1--166.

\bibitem{Mukhanov:1990me}
V. F. Mukhanov, H. A. Feldman and R. H. Brandenberger, Theory of cosmological perturbations, Phys. Rept. 215 (1992) 203--333.

\bibitem{Weinberg:2008zzc}
S. Weinberg, Cosmology,  Oxford University Press, 2008.

\bibitem{Birrell:1982ix}
N. D. Birrell and P. C. W. Davies, Quantum Fields in Curved Space. Cambridge Monographs on Mathematical Physics. Cambridge University Press, Cambridge, UK, 1982, 10.1017/CBO9780511622632.

\bibitem{Fulling:1989nb}
S. A. Fulling, Aspects of Quantum Field Theory in Curved Space-time, vol. 17. 1989.

\bibitem{Parker:2009uva}
L. E. Parker and D. Toms, Quantum Field Theory in Curved Spacetime: Quantized Field and Gravity. Cambridge Monographs on Mathematical Physics. Cambridge University Press, 8, 2009, 10.1017/CBO9780511813924.

\bibitem{tHooft:1972tcz}
G. 't Hooft and M. J. G. Veltman, Regularization and renormalization of gauge fields, Nucl. Phys. B 44 (1972) 189--213.

\bibitem{tHooft:1974toh}
G. 't Hooft and M. J. G. Veltman, One-loop divergencies in the theory of gravitation, Ann. Inst. H. Poincare Phys. Theor. A 20 (1974) 69--94.

\bibitem{Bollini:1972ui}
C. G. Bollini and J. J. Giambiagi, Dimensional renormalization: The number of dimensions as a regularizing parameter, Nuovo Cim. B 12 (1972) 20--26.

\bibitem{Deser:1974cz}
S. Deser and P. van Nieuwenhuizen, One-loop divergences of quantized Einstein-Maxwell fields, Phys. Rev. D 10 (1974) 401.

\bibitem{Dowker:1975tf}
J. S. Dowker and R. Critchley, Effective Lagrangian and energy-momentum tensor in de Sitter space, Phys. Rev. D 13 (1976) 3224.

\bibitem{Barvinsky:1985an}
A. O. Barvinsky and G. A. Vilkovisky, The generalized Schwinger-DeWitt technique in gauge theories and quantum gravity, Phys. Rept. 119 (1985) 1--74.

\bibitem{Onemli:2002hr}
V. K. Onemli and R. P. Woodard, Super-acceleration from massless, minimally coupled $\phi^4$, Class. Quant. Grav. 19 (2002) 4607, [\href{https://arxiv.org/abs/gr-qc/0204065}{gr-qc/0204065}].

\bibitem{Brunier:2004sb}
T. Brunier, V. K. Onemli and R. P. Woodard, Two loop scalar self-mass during inflation, Class. Quant. Grav. 22 (2005) 59--84, [\href{https://arxiv.org/abs/gr-qc/0408080}{gr-qc/0408080}].

\bibitem{Miao:2005am}
S.-P. Miao and R. P. Woodard, The fermion self-energy during inflation, Class. Quant. Grav. 23 (2006) 1721--1762, [\href{https://arxiv.org/abs/gr-qc/0511140}{gr-qc/0511140}].

\bibitem{Prokopec:2008gw}
T. Prokopec, N. C. Tsamis and R. P. Woodard, Two loop stress-energy tensor for inflationary scalar electrodynamics, Phys. Rev. D 78 (2008) 043523, [\href{https://arxiv.org/abs/0802.3673}{0802.3673}].

\bibitem{Miao:2010vs}
S. P. Miao, N. C. Tsamis and R. P. Woodard, De Sitter breaking through infrared divergences, J. Math. Phys. 51 (2010) 072503, [\href{https://arxiv.org/abs/1002.4037}{1002.4037}].

\bibitem{Glavan:2021adm}
D. Glavan, S. P. Miao, T. Prokopec and R. P. Woodard, Large logarithms from quantum gravitational corrections to a massless, minimally coupled scalar on de Sitter, JHEP 03 (2022) 088, [\href{https://arxiv.org/abs/2112.00959}{2112.00959}].

\bibitem{Glavan:2020gal}
D. Glavan, S. P. Miao, T. Prokopec and R. P. Woodard, Single graviton loop contribution to the self-mass of a massless, conformally coupled scalar on de Sitter background, Phys. Rev. D 101 (2020) 106016, [\href{https://arxiv.org/abs/2003.02549}{2003.02549}].


\bibitem{Ballesteros:2024qqx}
G. Ballesteros, J. Gamb\'in Egea and F. Riccardi, Finite Parts of Inflationary Loops, JHEP 06 (2025) 098, [\href{https://arxiv.org/abs/2411.19674}{2411.19674}].

\bibitem{Braglia:2025cee}
M. Braglia and L. Pinol, One-loop renormalization of the effective field theory of inflationary fluctuations from gravitational interactions, Phys. Rev. D 113 (2026) 063513, [\href{https://arxiv.org/abs/2504.07926}{2504.07926}].

\bibitem{Park:2011ww}
S. Park and R. P. Woodard, Scalar contribution to the graviton self-energy during inflation, Phys. Rev. D 83 (2011) 084049, [\href{https://arxiv.org/abs/1101.5804}{1101.5804}].

\bibitem{Park:2011kg}
S. Park and R. P. Woodard, Inflationary scalars don't affect gravitons at one loop, Phys. Rev. D 84 (2011) 124058, [\href{https://arxiv.org/abs/1109.4187}{1109.4187}].

\bibitem{Leonard:2014zua}
K. E. Leonard, S. Park, T. Prokopec and R. P. Woodard, Representing the graviton self-energy on de Sitter background, Phys. Rev. D 90 (2014) 024032, [\href{https://arxiv.org/abs/1403.0896}{1403.0896}].

\bibitem{Miao:2024atw}
S. P. Miao, N. C. Tsamis and R. P. Woodard, Alternate computation of gravitational effects from a single loop of inflationary scalars, JHEP 07 (2024) 099, [\href{https://arxiv.org/abs/2405.00116}{2405.00116}].

\bibitem{Miao:2024nsz}
S. P. Miao, N. C. Tsamis and R. P. Woodard, Summing gravitational effects from loops of inflationary scalars, Class. Quant. Grav. 41 (2024) 215007, [\href{https://arxiv.org/abs/2405.01024}{2405.01024}].

\bibitem{Dimastrogiovanni:2022afr}
E. Dimastrogiovanni, M. Fasiello and L. Pinol, Primordial stochastic gravitational wave background anisotropies: in-in formalization and applications, JCAP 09 (2022) 031, [\href{https://arxiv.org/abs/2203.17192}{2203.17192}].

\bibitem{Comelli:2022ikb}
D. Comelli, M. Di Giambattista, L. Pilo and R. Rollo, Quantum corrections to the stochastic gravitational wave background, [\href{https://arxiv.org/abs/2202.04968}{2202.04968}].

\bibitem{Kong:2024lac}
J. Kong, J. Jeon and J.-O. Gong, Scalar one-loop tensor power spectrum during single-field inflation, [\href{https://arxiv.org/abs/2410.16688}{2410.16688}].

\bibitem{Firouzjahi:2023btw}
H. Firouzjahi, Loop corrections in gravitational wave spectrum in single field inflation, Phys. Rev. D 108 (2023) 043532, [\href{https://arxiv.org/abs/2305.01527}{2305.01527}].

\bibitem{FengFermionTensor}
K. Feng, Y.-F. Cai and Y.-S. Piao, IR divergence in inflationary tensor perturbations from fermion loops, [\href{https://arxiv.org/abs/1207.4405}{1207.4405}].



\bibitem{BGRbis}
G. Ballesteros, J. Gamb\'in Egea and F. Riccardi, Finite parts of inflationary loops II, JHEP 07 (2026) 059, [\href{https://arxiv.org/abs/2512.20467}{2512.20467}].

\bibitem{BallesterosBackgroundIndependent}
G.~Ballesteros, J.~Gamb\'in Egea and F.~Riccardi, Background-independent one-loop renormalization of tensor and scalar primordial spectra, JHEP 11 (2026) 054, [\href{https://arxiv.org/abs/2607.06042}{2607.06042}].

\bibitem{delRioTensorBounds}
A. del Rio, R. Durrer and S. P. Patil, Tensor bounds on the hidden universe, JHEP 12 (2018) 094, [\href{https://arxiv.org/abs/1808.09282}{1808.09282}].

\bibitem{OtaExcitedTensor}
A. Ota, M. Sasaki and Y. Wang, One-loop tensor power spectrum from an excited scalar field during inflation, Phys. Rev. D 108 (2023) 043542, [\href{https://arxiv.org/abs/2211.12766}{2211.12766}].

\bibitem{LiNoncanonicalTensor}
Z. Li, C. Yuan and Q.-G. Huang, One-loop tensor power spectrum from a non-canonical spectator field during inflation, JCAP 06 (2026) 082, [\href{https://arxiv.org/abs/2601.08675}{2601.08675}].

\bibitem{Schwinger}
J.~Schwinger, Brownian motion of a quantum oscillator, J. Math. Phys. 2 (1961) 407.

\bibitem{Keldysh}
L.~V.~Keldysh, Diagram technique for nonequilibrium processes, Sov. Phys. JETP 20 (1965) 1018.

\bibitem{Calzetta}
E.~Calzetta and B.~L.~Hu, Closed-time-path functional formalism in curved spacetime, Phys. Rev. D 35 (1987) 495.

\bibitem{Maldacena}
J.~Maldacena, Non-Gaussian features of primordial fluctuations in single field inflationary models, JHEP 05 (2003) 013, [\href{https://arxiv.org/abs/astro-ph/0210603}{astro-ph/0210603}].

\bibitem{Weinberg:2005vy}
S. Weinberg, Quantum contributions to cosmological correlations, Phys. Rev. D 72 (2005) 043514, [\href{https://arxiv.org/abs/hep-th/0506236}{hep-th/0506236}].

\bibitem{Weinberg2006}
S.~Weinberg, Quantum contributions to cosmological correlations II: Can these corrections become large?, Phys. Rev. D 74 (2006) 023508, [\href{https://arxiv.org/abs/hep-th/0605244}{hep-th/0605244}].

\bibitem{ChenWang}
X.~Chen and Y.~Wang, Quasi-single field inflation and non-Gaussianities, JCAP 04 (2010) 027, [\href{https://arxiv.org/abs/0911.3380}{0911.3380}].


\bibitem{FrobConformalTensor}
M. B. Fr\"ob, A. Roura and E. Verdaguer, One-loop gravitational wave spectrum in de Sitter spacetime, JCAP 08 (2012) 009, [\href{https://arxiv.org/abs/1205.3097}{1205.3097}].

\bibitem{FrobRiemannCorrelator}
M. B. Fr\"ob, A. Roura and E. Verdaguer, Riemann correlator in de Sitter including loop corrections from conformal fields, JCAP 07 (2014) 048, [\href{https://arxiv.org/abs/1403.3335}{1403.3335}].

\bibitem{Perez}
G.~P\'erez-Nadal, A.~Roura and E.~Verdaguer, Stress tensor fluctuations in de Sitter spacetime, JCAP 05 (2010) 036, [\href{https://arxiv.org/abs/0911.4870}{0911.4870}].

\bibitem{Hauser}
A. Hauser and M. Laine, Matching second-order classical and 1-loop quantum tensor power spectra in de Sitter spacetime, JHEP 11 (2026) 167, [\href{https://arxiv.org/abs/2605.27910}{2605.27910}].

\bibitem{Foraci}
A.~J.~Foraci, C.~Litos and R.~P.~Woodard,
``Sensing the inflationary production of scalars,''
Class. Quant. Grav. \textbf{43} (2026) no.20, 205020
%doi:10.1088/1361-6382/aeaf36
[\href{https://arxiv.org/abs/2606.17963}{2606.17963}].
%0 citations counted in INSPIRE as of 09 Dec 2026

\bibitem{EmaSoftTensor}
Y. Ema, M. Hong, R. Jinno and K. Mukaida, Cancellation of one-loop correction to soft tensor power spectrum, JCAP 01 (2026) 040, [\href{https://arxiv.org/abs/2506.15780}{2506.15780}].

\bibitem{Goldberger}
W.~D.~Goldberger, L.~Hui and A.~Nicolis, One-particle-irreducible consistency relations for cosmological perturbations, Phys. Rev. D 87 (2013) 103520, [\href{https://arxiv.org/abs/1303.1193}{1303.1193}].

\bibitem{orig45}
M. Braglia and L. Pinol, Freezing of the renormalized one-loop primordial scalar power spectrum, [\href{https://arxiv.org/abs/2504.13136}{2504.13136}].

\bibitem{orig42}
J. Martin, Everything you always wanted to know about the cosmological constant problem (but were afraid to ask), Comptes Rendus Physique 13 (2012) 566--665, [\href{https://arxiv.org/abs/1205.3365}{1205.3365}].

\bibitem{orig43}
E. Kh. Akhmedov, Vacuum energy and relativistic invariance, [\href{https://arxiv.org/abs/hep-th/0204048}{hep-th/0204048}].

\bibitem{orig44}
H. Firouzjahi, Cosmological constant problem on the horizon, Phys. Rev. D 106 (2022) 083510, [\href{https://arxiv.org/abs/2201.02016}{2201.02016}].

\bibitem{Firouzjahi:2023wbe}
H. Firouzjahi and H. Sheikhahmadi, Vacuum zero point energy and its statistical correlations in dS background, Phys. Rev. D 108 (2023) 065002, [\href{https://arxiv.org/abs/2307.00977}{2307.00977}].

\bibitem{Firouzjahi:2024tyt}
H. Firouzjahi, Upper bounds on the mass of fundamental fields from primordial universe, [\href{https://arxiv.org/abs/2406.18435}{2406.18435}].

\bibitem{VassilevichCT}
D.~V.~Vassilevich, Heat kernel expansion: user's manual, Phys. Rept. 388 (2003) 279, [\href{https://arxiv.org/abs/hep-th/0306138}{hep-th/0306138}].

\bibitem{Markkanen:2018bfx}
T.~Markkanen, S.~Nurmi, A.~Rajantie and S.~Stopyra,
The 1-loop effective potential for the Standard Model in curved spacetime,
JHEP 06 (2018) 040, [\href{https://arxiv.org/abs/1804.02020}{1804.02020}].

\bibitem{Franchino}
S. A. Franchino-Vi\~nas, T. de Paula Netto and O. Zanusso, Vacuum effective actions and mass-dependent renormalization in curved space, Universe 5 (2019) 67, [\href{https://arxiv.org/abs/1902.03167}{1902.03167}].

\bibitem{Appelquist}
T.~Appelquist and J.~Carazzone, Infrared singularities and massive fields, Phys. Rev. D 11 (1975) 2856.

\bibitem{Donoghue}
J.~F.~Donoghue, General relativity as an effective field theory, Phys. Rev. D 50 (1994) 3874, [\href{https://arxiv.org/abs/gr-qc/9405057}{gr-qc/9405057}].

\bibitem{Allen}
B.~Allen, Vacuum states in de Sitter space, Phys. Rev. D 32 (1985) 3136.

\bibitem{Firouzjahi:2024faf}
H. Firouzjahi and H. Sheikhahmadi, Vacuum zero point energy of self-interacting quantum fields in dS background, Phys. Rev. D \textbf{109}, 125005, 2024, [\href{https://arxiv.org/abs/2403.10463}{2403.10463}].




\end{thebibliography}
\end{document}